%% file: main.tex
\documentclass[lettersize,journal]{IEEEtran}
\usepackage{xcolor}  
\usepackage[colorlinks,linkcolor=blue,anchorcolor=blue,citecolor=blue, urlcolor=black]{hyperref} 
\usepackage{amsthm} 
\usepackage{amsmath,amsfonts}
\usepackage{algorithmic}
\usepackage{array} 
\usepackage[justification=raggedright,singlelinecheck=false]{caption}
\usepackage[caption=false,font=footnotesize,labelfont=rm,textfont=rm]{subfig}
\usepackage[english]{babel}
\usepackage[T1]{fontenc}
\usepackage[utf8]{inputenc}

\usepackage{url} 
\usepackage{threeparttable}
\usepackage{amsmath,amsfonts,amssymb,bm}
\usepackage[ruled,vlined,linesnumbered]{algorithm2e}
\usepackage{tcolorbox}  
\usepackage{xcolor}    
\usepackage{multirow}
\usepackage{stmaryrd}
\usepackage{enumitem}
\usepackage{chngcntr} 
\usepackage{framed}  
\usepackage{tikz}
\newtheorem{myDef}{Definition}

\usepackage{graphicx} 
\usepackage{booktabs} 
\usepackage[normalem]{ulem}
\usepackage{cite}
\usepackage[capitalise]{cleveref}
\usepackage{stfloats}

\newtheorem{myTheo}{Theorem}

\newcommand*\halfcirc[1][0.6ex]{%
	\begin{tikzpicture}
	\draw[fill] (0,0)-- (90:#1) arc (90:270:#1) -- cycle ;
	\draw (0,0) circle (#1);
	\end{tikzpicture}}
    
\newcommand*{\circled}[1]{\lower.7ex\hbox{\tikz\draw (0pt, 0pt)%
    circle (.5em) node {\makebox[0.5em][c]{\small #1}};}}
    
\newcommand*\emptycircc[1][0.5ex]{\tikz\draw (0,0) circle (#1);} 
   
\newcommand*\fullcircc[1][0.5ex]{\tikz\fill (0,0) circle (#1);} 

\newcommand{\nscircc}{\textemdash}
\usepackage{bbding}

\usepackage{orcidlink}
\newcommand{\orcidup}[1]{%
    \raisebox{0.45ex}{\orcidlink{#1}}%
}

\usepackage [
    n,
    advantage,
    operators,
    sets,
    adversary,
    landau,
    probability,
    notions,
    logic,
    ff, 
    mm,
    primitives,
    events,
    complexity,
    oracles,
    asymptotics,
    keys
]{cryptocode}


\input{commanddefs}

\begin{document}

\title{$\sysname$: Dynamic and Verifiable\texorpdfstring{\\}{ }Cross-Chain Identity Governance}

 \author{
        Jie~Yin\orcidup{0000-0002-4891-7593},~
        Fuyi Wang\orcidup{0000-0002-8216-3238},~
       Yang~Xiao\orcidup{0000-0003-1410-0486},~
        Qingqi~Pei\orcidup{0000-0001-7601-5434},~
      Jianying~Zhou\orcidup{0000-0003-0594-0432},~ 
      Jianfeng~Ma\orcidup{0000-0003-4251-1143}~
       and~ Chengjin Yang\orcidup{0009-0006-5081-1719}
\IEEEcompsocitemizethanks{
\IEEEcompsocthanksitem Jie Yin, Yang Xiao,  Qingqi Pei, and Jianfeng Ma  are with the Xidian University, Xi’an, China. 
 (\protect E-mail: yinjie@xidian.edu.cn, yxiao@xidian.edu.cn, qqpei@mail.xidian.edu.cn, jfma@mail.xidian.edu.cn).
\IEEEcompsocthanksitem Fuyi Wang is with the Enterprise AI and Data Analytics Hub, RMIT University, VIC 3053, Australia. (\protect E-mail: fuyi.wang@rmit.edu.au).
\IEEEcompsocthanksitem Jianying Zhou is with the Singapore University of Technology and Design, Singapore 487372. (\protect E-mail: jianying\_zhou@sutd.edu.sg).
\IEEEcompsocthanksitem Chengjin Yang is with the Xi'an Jiaotong University, Xi’an, China. (\protect E-mail: cjyang2643@stu.xjtu.edu.cn). 
\IEEEcompsocthanksitem  Qingqi Pei and Yang Xiao are the corresponding authors.
}}
\markboth{}%
{Yin \MakeLowercase{\textit{et al.}}: Dynamic and Verifiable Cross-Chain Identity Governance}

\maketitle

\begin{abstract}
Web3 has evolved into a multi-chain ecosystem, yet identity and trust remain fragmented: verified users and reputable entities cannot carry their credibility across chains.
Existing frameworks based on Decentralized Identifiers (DIDs) support reusable credentials but lack protocol-level lifecycle governance, so identity states are difficult to authenticate and accept across chains.

To address this gap, we present $\sysname$, a dynamic and verifiable framework for cross-chain identity governance that enables target domains to accept source-authorized identity and credential states under evolving committee policies.
At its core, a Predicate-Weighted Threshold Signature ($\PWTS$) scheme encodes weighted, predicate-constrained authorization as a succinct certificate in which the same signer subset both produces the aggregate signature and satisfies the required weight and policy predicate, preventing semantic splicing and enabling compact verification.
An incentive mechanism based on a Verifiable Trust Index (VTI) governs committee evolution: publicly verifiable VTI states determine governance authority, while penalties and lost future benefits deter attributable misconduct and rational collusion. Authenticated committee responses further yield publicly verifiable attribution evidence without a single trusted auditor.
We prove certificate unforgeability, context and same-subset binding, selection-witness privacy relative to public inputs, and publicly verifiable audit opening.
Experiments show that $\sysname$ reduces cross-chain authentication latency by 81\% compared with the state-of-the-art Zecchini scheme, with $O(1)$ core certificate verification.

\end{abstract}


\section{Introduction} \label{sec:introduction}

\IEEEPARstart{W}{ith} the rapid evolution of blockchain technology, multi-chain ecosystems have become a core component of Web3 infrastructure~\cite{cao2026web3survey}. In Decentralized Finance (DeFi)~\cite{schar2021defi}, for example, assets and messages can flow across heterogeneous blockchains through cross-chain  interoperability protocols such as IBC~\cite{cosmoswhitepaper2016} and zkBridge~\cite{zkbridge2022}, enabling a high degree of asset and state composability. This multi-chain architecture significantly improves scalability, innovation velocity, and capital efficiency, and is increasingly becoming the default operating model for Web3 applications.
However, in stark contrast to their fluid mobility, identity and trust remain largely confined to single-chain silos, revealing a missing trust layer for multi-chain ecosystems. 
As a result, honest participants cannot readily reuse their verified identities and established reputations across networks. For example, an address that has passed strict Know-Your-Customer (KYC) checks on Ethereum may still appear anonymous and untrusted on another chain, and a verifier with a long-standing reputation in one network cannot easily reuse its credibility when joining a new one. In contrast, malicious actors can exploit this gap to evade accountability simply by migrating across chains. Thus, despite the free flow of assets, cross-chain trust fragmentation induces security asymmetry and verification overhead.

Decentralized identity frameworks based on Decentralized Identifiers (DIDs) and Verifiable Credentials (VCs) provide a natural starting point to mitigate cross-chain identity silos and trust fragmentation~\cite{DIDFoundation2020,VCsmodel2019}. In principle, users can complete KYC once and obtain reusable identity credentials, which can then be presented across DeFi protocols and other Web3 services on different chains. 
For example, a new rollup-based lending or governance protocol could accept credentials issued by an Ethereum-based issuer rather than establish a separate identity whitelist~\cite{arbitrumNitro2022}.
However, credential reuse requires target services to reflect subsequent source-chain identity updates and revocations in their acceptance decisions. Existing schemes largely focus on identity representation and static attribute proofs, but lack explicit mechanisms for consistently enforcing these state changes across chains~\cite{bai2023crosschain,xie2023cross,zecchini2023building,zhang2025efficient}.
The key challenge is to ensure that target services verifiably account for identity-state changes when accepting cross-chain requests (\textbf{Challenge \circled{1}}).

To support cross-chain identity lifecycle operations, a committee can verify identity-state requests and provide collective endorsements for target chains.
However, governance participants may benefit from deviating from the protocol, motivating accountability and incentive mechanisms to constrain rational misconduct~\cite{RanchalPedrosa2022Trap,shu2026trustworthy}.
In a continuously operating identity system, verified misconduct should also affect a member's authority over subsequent requests.
Governance therefore needs to use verifiable behavioral records to update member eligibility and decision-making authority.
These updates must govern subsequent endorsements, so that target chains accept requests under the applicable governance rules.
Adapting governance authority to verified behavior and enforcing these updates constitutes the second challenge (\textbf{Challenge \circled{2}}).

Collective signatures provide a promising foundation for enforcing evolving governance rules.
Multisignature and threshold-signature schemes enable target chains to verify collective approval~\cite{desmedt1988,gennaro1996,shoup2000,BDN18-asiacrypt,wang2024threshold}, while weighted and dynamic constructions support differentiated authority and flexible approval rules~\cite{hinTS2024,DynaHinTS2025}.
For cross-chain identity governance, however, collective approval must be evaluated against the authorization conditions of the corresponding epoch.
The actual endorsers must be eligible, meet the required weight threshold, and satisfy the policy for the requested identity operation.
When an endorsement is audited, the participation evidence must identify those same endorsers.
Supporting these properties separately is insufficient unless their consistency is also verified.
For example, without signer-set binding, a valid signature from signers below the weight threshold could be paired with a separate proof that another set meets it. The missing guarantee is consistency across authorization components. A signature may be valid for one signer set, while a separately verified weight or policy proof refers to another.
This motivates succinct, publicly verifiable evidence binding signer eligibility, weight, policy satisfaction, and auditability to the same signer set, endorsement, and governance epoch.

\begin{tcolorbox}[
colback=gray!10,
colframe=gray!50,
title=A key problem]
How can evolving governance authority be verifiably enforced in cross-chain identity operations?
\end{tcolorbox}

To address these challenges, we propose $\sysname$, a framework for dynamic and verifiable cross-chain identity governance.
$\sysname$ enables target chains to verify collective
endorsements of identity states while adapting committee
eligibility and signing weights to authenticated
behavioral records.
To address Challenge~\circled{1}, we construct a Predicate-Weighted Threshold Signature (\PWTS) scheme. It overcomes the consistency gap between independently verified authorization components by certifying that the same eligible signer subset produces the aggregate signature
and satisfies the applicable weight threshold and policy predicate.
The scheme further binds audit evidence to the same signer subset, request, and epoch,
enabling target chains to verify the authorization behind identity-state endorsements and apply their acceptance rules.
To address Challenge~\circled{2}, the framework computes
a Verifiable Trust Index (VTI) from authenticated governance
events to update member eligibility and signing weights.
$\PWTS$ applies established eligibility, weight, and policy requirements to subsequent requests.
Rewards and penalties incentivize honest participation,
and our incentive analysis establishes a sufficient condition
for deterring self-financing rational collusion.

Our contributions are as follows.

\begin{itemize}[leftmargin=*, nosep]
\item We construct \PWTS, which jointly certifies that the same eligible signer subset generates the aggregate signature and satisfies the required weight threshold and policy predicate for a given request and epoch. The construction supports succinct verification, selection-witness privacy relative to public inputs, and publicly verifiable audit opening bound to the certified signer subset.

\item We design $\sysname$, a cross-chain identity governance framework supporting verifiable acceptance of DID, issuer-authorization, and credential-status facts.
Its VTI-based mechanism derives member eligibility and
signing weights from authenticated behavioral records,
while $\PWTS$ enforces the resulting authority in subsequent
endorsements. We develop an incentive model and derive a sufficient condition for deterring self-financing rational collusion.

\item We formally prove the security properties of $\PWTS$ and $\sysname$, including certificate unforgeability, context binding, privacy, and auditability. We implement a cross-chain prototype and evaluate certificate construction, target-chain verification, DID/VC operations, and adversarial committee governance. The prototype achieves an 81\% reduction in per-request cross-chain authentication latency compared with
Zecchini'23~\cite{zecchini2023building}, while supporting $O(1)$ core certificate verification against the installed epoch context.
\end{itemize}

The remainder of this paper is organized as follows.
Section~\ref{sec:related} reviews related work.
Section~\ref{sec:preliminary} introduces the preliminaries.
Section~\ref{sec:problem} presents the system overview,
including the system model, threat model, and design goals.
Section~\ref{method_did} describes the $\PWTS$ scheme and the construction of $\sysname$.
Section~\ref{method_game} details VTI-based committee
governance. Section~\ref{sec:secure} presents the security analysis. Section~\ref{sec:results} reports the experimental evaluation. Finally, Section~\ref{sec:conclusions} concludes the paper and outlines future work. 

\section{Related Work}\label{sec:related}

\begin{table*}[!t]
\caption{Comparison of cross-chain schemes. (\textit{\fullcircc = supported; \halfcirc=partially supported; \emptycircc = unsupported; \nscircc = unspecified}).
}
\label{tab:cc_comparison}
\centering
\resizebox{\textwidth}{!}{
\begin{tabular}{c l | c c c c c c | c c c c c | c}
\toprule
\multicolumn{2}{c|}{Properties / Functions}
& \multicolumn{6}{c|}{Cross-chain (Asset) Protocols}
& \multicolumn{5}{c|}{Cross-chain DID Systems}
& \textbf{This work} \\
\cmidrule(lr){3-8}\cmidrule(lr){9-13}  \cmidrule(lr){14-14}
&
& \cite{PolkadotPoS} 
& \cite{axelar_whitepaper} 
& \cite{thyagarajan2022universal}
& \cite{malavolta2019anonymous}
& \cite{Yin2022Bool} 
& \cite{han2024p2c2t}
& \cite{zecchini2023building}
& \cite{ghosh2021dcnim}
& \cite{xie2021crosschain}
& \cite{tran2024crosscert}
& \cite{zhang2025csi_did} 
& \textbf{$\sysname$} \\
\midrule
\multirow{5}{*}{Functions}
& Payload support
& MSG, AS  & MSG, AS  &  AS & AS
& MSG,AS & AS
& ID & ID & AS & ID
& ID
& ID, MSG \\
& Verifiable governance certificate
& \fullcircc  & \fullcircc  &  \emptycircc & \emptycircc
& \fullcircc & \emptycircc
& \emptycircc & \emptycircc & \emptycircc & \emptycircc
& \fullcircc
& \fullcircc\\

& Dynamic committee membership
& \fullcircc  & \emptycircc & \emptycircc & \emptycircc
& \fullcircc & \emptycircc
& \nscircc & \emptycircc  & \emptycircc & \emptycircc
& \emptycircc
& \fullcircc \\
& Dynamic weighted authorization
& \emptycircc & \fullcircc & \emptycircc & \emptycircc
& \emptycircc & \emptycircc
& \nscircc &  \halfcirc & \emptycircc & \emptycircc
& \emptycircc
& \fullcircc \\
& Cross-domain credential lifecycle
& \emptycircc & \emptycircc & \emptycircc & \emptycircc
& \emptycircc & \emptycircc
& \halfcirc & \halfcirc  & \emptycircc & \emptycircc
& \emptycircc
& \fullcircc \\
\midrule
\multirow{7}{*}{\begin{tabular}{@{}c@{}}Security\\Property\end{tabular}}
& Unforgeability
& \fullcircc & \fullcircc & \fullcircc & \fullcircc & \fullcircc & \fullcircc
& \fullcircc & \fullcircc & \fullcircc & \fullcircc & \fullcircc
& \fullcircc \\
& Same-subset binding 
& \emptycircc & \emptycircc & \emptycircc & \emptycircc & \emptycircc & \emptycircc
& \emptycircc & \emptycircc & \emptycircc & \emptycircc & \emptycircc
& \fullcircc \\
& Sybil resistance
& \fullcircc & \fullcircc & \emptycircc & \emptycircc & \nscircc & \emptycircc
& \emptycircc & \fullcircc & \fullcircc & \nscircc & \nscircc
& \fullcircc \\
& Selection privacy
& \emptycircc & \emptycircc & \emptycircc & \emptycircc & \fullcircc & \emptycircc
& \emptycircc & \nscircc & \emptycircc & \emptycircc & \emptycircc
& \fullcircc \\
& Accountability / auditability
& \fullcircc & \fullcircc & \emptycircc & \emptycircc & \nscircc & \nscircc
& \fullcircc & \fullcircc & \fullcircc & \fullcircc & \nscircc
& \fullcircc \\
& Payload privacy
& \emptycircc & \emptycircc & \emptycircc & \fullcircc & \emptycircc & \fullcircc
& \emptycircc & \emptycircc & \emptycircc & \fullcircc & \nscircc
& \fullcircc \\
& Robustness / liveness
& \fullcircc & \fullcircc & \nscircc & \fullcircc & \fullcircc & \fullcircc
& \fullcircc & \fullcircc & \fullcircc & \fullcircc & \fullcircc
& \fullcircc \\
\bottomrule
\end{tabular}
}
\begin{minipage}{\textwidth}
\footnotesize
\vspace{1mm}
\textbf{Payload}: the application-level content carried by a cross-chain message: AS=asset, ID=identity or credentials, MSG=message. \\
\textit{Note:} For $\sysname$, selection privacy is defined relative to public certificate fields.
\end{minipage}
\end{table*}

\textbf{Cross-Chain Asset Protocols.}
Most cross-chain protocols transfer assets or messages and fall into three categories. Relay-based ecosystems, such as Polkadot~\cite{PolkadotPoS} and Axelar~\cite{axelar_whitepaper}, connect heterogeneous chains through routing and verification layers. Hash Time-Locked Contract (HTLC)-based protocols enable atomic exchanges without intermediaries~\cite{thyagarajan2022universal}, including anonymous swaps~\cite{malavolta2019anonymous}. Committee-based bridges delegate authorization to validator groups and increasingly use threshold cryptography and hidden committees, as in Bool Network~\cite{Yin2022Bool} and P2C2T~\cite{han2024p2c2t}. These protocols remain asset-centric, whereas $\sysname$ binds committee authorization to evolving identity states, member eligibility, and the governance policy.

\textbf{Cross-Chain Decentralized Identity Protocols.}
Decentralized identity systems based on the W3C DID and VC standards~\cite{DIDFoundation2020,VCsmodel2019} provide portable identity representations, but most deployments remain confined to individual ledgers. Early cross-chain DID protocols combine VC proofs or signatures with relayers or gateways to transfer identity assertions across ledgers~\cite{xie2021crosschain,xie2023cross,bai2023crosschain}. Later designs reduce verification overhead through threshold-signature authentication~\cite{zhang2025efficient}, verify source-chain state through blockchain relays~\cite{zecchini2023building}, introduce shared identity layers for permissioned networks~\cite{ghosh2021dcnim}, or improve privacy and expressiveness with zero-knowledge proofs~\cite{tran2024crosscert} and universal credentials~\cite{zhang2025csi_did}. However, they provide limited protocol-level support for enforcing dynamic credential lifecycles or binding identity, policy, and trust weights into a unified, verifiable authorization mechanism.

Table~\ref{tab:cc_comparison} compares representative cross-chain protocols and DID systems. Unlike existing approaches, $\sysname$ jointly supports dynamic weighted authorization, cross-domain credential lifecycle governance, and same-subset binding.

\section{Preliminaries} 
\label{sec:preliminary}

Let $\mathbb{F}$ be a finite field and $\mathbb{G}$ a cyclic group of prime order $p$ with generator $g$. Let $e: \mathbb{G} \times \mathbb{G} \rightarrow \mathbb{G}_T$ be a bilinear pairing. For simplicity, we write the pairing in symmetric form; in asymmetric instantiations, public keys and signatures lie in the two distinct source groups $\mathbb{G}_1$ and $\mathbb{G}_2$. Let $H$ and $H_0$ be domain-separated,
collision-resistant hash functions: $H$ is used for message binding, Merkle commitments, and audit tags, and $H_0$ for DID/VC payloads. Let $ H_1: \{0,1\}^* \rightarrow \mathbb{G}$ be a hash-to-group function.  Let ${\C{}}$ be a committee of $n$ members with threshold $T$, and let $[n]:=\{1,\cdots,n\}$ denote their index set.  

\textbf{BLS Multisignature.} \label{TS}
Each member $i\in[n]$ independently generates a BLS key pair $(sk_i,pk_i)$~\cite{boneh2003aggregate}, where
$sk_i\in\mathbb{Z}_p^*$ and $pk_i=g^{sk_i}$,
and registers $pk_i$ with a verified proof of
possession (PoP).
For a common message $M$, member $i$ computes
$\sigma_i=H_1(M)^{sk_i}$.
For a signer subset $S\subseteq[n]$, the aggregate
signature and public key are
$
\sigma_S=\prod_{i\in S}\sigma_i,\ 
g_\mu=\prod_{i\in S}pk_i.
$
Verification checks
$e(g,\sigma_S)=e(g_\mu,H_1(M))$.

\textbf{NIZK Proofs.}\label{NIZK}
We employ a CRS-model zk-SNARK (e.g.,
Groth16~\cite{groth16}), assuming completeness,
knowledge soundness, and zero knowledge.
For an NP relation $\mathcal{R}$, its algorithms are:

\begin{itemize}[leftmargin=*, nosep]
  \item $\mathsf{ZK.KeyGen}(\mathcal{R})
  \rightarrow (pk_{\rm zk},vk_{\rm zk})$:
  Given $\mathcal{R}$, performs relation-specific setup and outputs a proving key $pk_{\rm zk}$ and a verification key $vk_{\rm zk}$.

  \item $\mathsf{ZK.Prove}(pk_{\rm zk},
  \mathbf{x},\mathbf{w})\rightarrow\pi$:
  Given public input $\mathbf{x}$ and private witness $\mathbf{w}$ with $\mathcal{R}(\mathbf{x},\mathbf{w})=1$, outputs a proof $\pi$.

  \item $\mathsf{ZK.Verify}(vk_{\rm zk},
  \mathbf{x},\pi)\rightarrow\{0,1\}$:
  Outputs $1$ if the proof verifies
  and $0$ otherwise.
\end{itemize}

\section{System Overview}
\label{sec:problem}

\subsection{System Model}\label{subsec:system-model} 

\begin{figure}[!t]
\centering
\includegraphics[width=\linewidth]{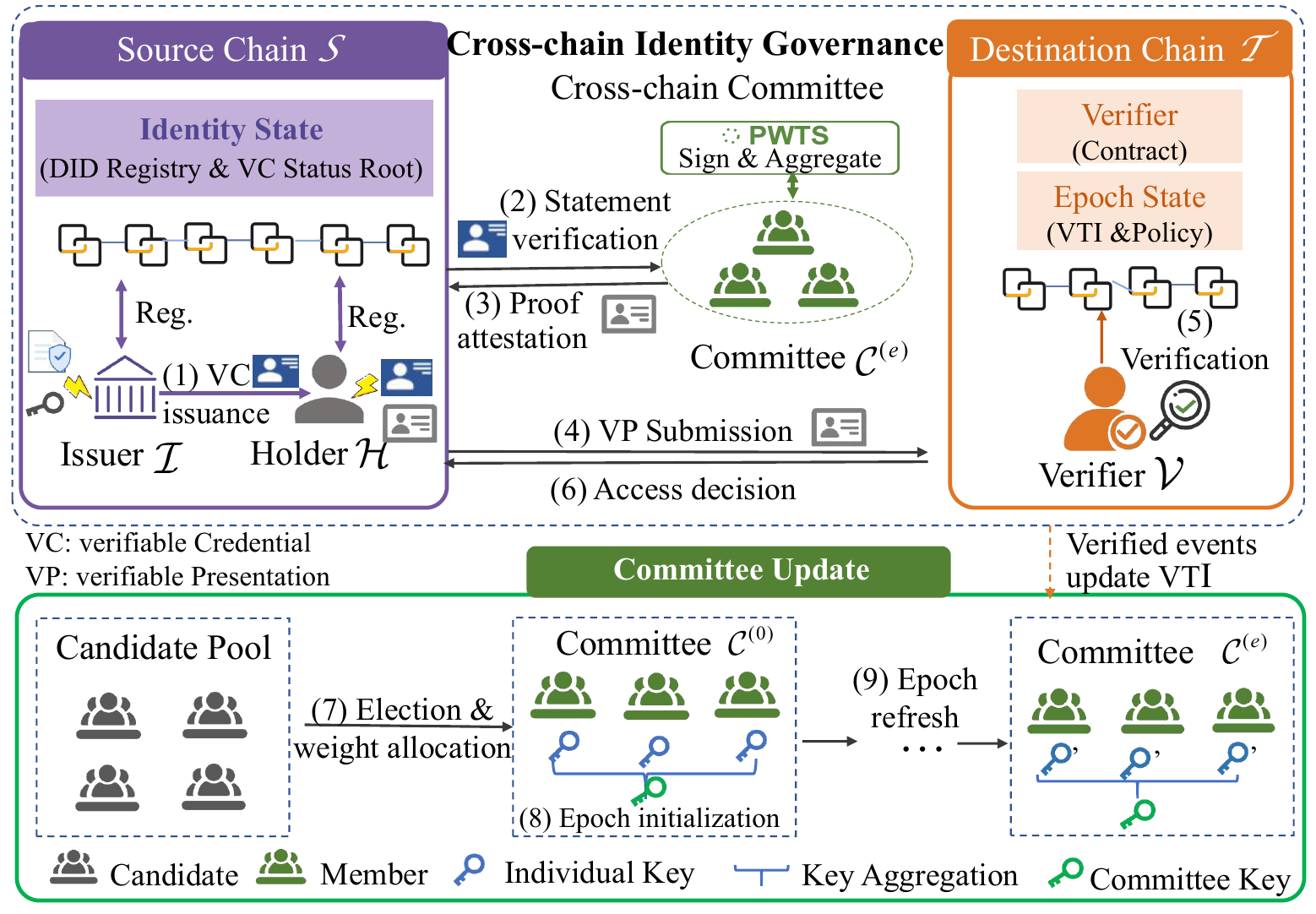}
\caption{System architecture.}
\label{fig_61}
\end{figure}

Fig.~\ref{fig_61} illustrates the system model, consisting of a source chain $\So{}$, a target chain $\T{}$, and an epoch-based committee $\C{}^{(e)}$. For each request, $\So{}$ maintains the authoritative identity state. To bridge the trust gap, $\C{}^{(e)}$ validates the source-chain evidence and collectively endorses the identity statement. The verifier on $\T{}$ then independently verifies this endorsement to make an access decision, eliminating the need for heavy cross-chain state synchronization. The labels $\So{}$ and $\T{}$ denote logical roles that may be reversed per request. The system involves four main entities:

\begin{itemize}[leftmargin=*, nosep]
    \item \textbf{Holder $\Ho{}$:} Referred to as the user, this entity registers decentralized identifiers, manages verifiable credentials (VCs), and initiates cross-chain requests.
    
    \item \textbf{Issuer $\I{}$:} An issuer is an authorized entity that registers on $\So{}$ and
    issues or revokes VCs. Its authorization and the corresponding credential status are maintained on $\So{}$. 
    
    \item \textbf{Verifier $\V{}$:}  A verifier is an application or contract on $\T{}$ that verifies committee-endorsed identity statements under the target-chain policy. It returns a decision or triggers the requested identity operation.  
    
    \item \textbf{Committee $\C{}^{(e)}$:} $\C{}^{(e)}$ is an epoch ($e$)-based weighted committee independent of the native blockchain consensus. Its members validate source-chain identity evidence and collectively endorse it for verification on  $\T{}$. The committee is selected from eligible candidates and rotated per epoch.
\end{itemize}

As shown in Fig.~\ref{fig_61}, an issuer first issues a VC to the holder on the source domain (\textbf{Step (1)}). To access a service in $\T{}$, the holder submits the credential-related statement and supporting source-domain evidence to the current committee (\textbf{Step (2)}), whose members validate the statement and jointly produce a $\PWTS$ certificate (\textbf{Step (3)}). The holder or an untrusted relayer then submits the VC, certificate, and required proofs as a Verifiable Presentation (VP) to $\T{}$ (\textbf{Step (4)}). The target-chain verifier checks them against the latest installed epoch context (\textbf{Step (5)}) and returns an access decision (\textbf{Step (6)}). In parallel, verifiable protocol events update the VTI values used for candidate election and weight allocation at the next epoch boundary (\textbf{Steps (7)--(8)}). 
At the epoch boundary, the audit committee refreshes and redistributes its decryption shares, while the protocol registers the elected members' BLS public keys and installs the updated roster, weights, threshold, and policy in the next epoch context (\textbf{Step (9)}).
Note that $\sysname$ relies on the source domain's finality and state-proof correctness as trusted prerequisites, delegating the actual state verification to the committee to shield the target domain.
A governance controller submits epoch-context updates through an administrator account authorized by the target contract.

\subsection{Threat Model}\label{Assumptions_and_Threat}
We consider a PPT adaptive mobile adversary $\mathcal{A}$ that observes all public transcripts, submits arbitrary inputs, and controls the untrusted aggregator/relayer to delay, drop, or reorder messages. $\mathcal{A}$ may corrupt committee members across epochs, provided the total weight of all exposed signing keys still valid in epoch $e$, including prior exposures, remains strictly below $T^{(e)}$.
Against $\mathcal{A}$, our cross-chain safety guarantees inherently rely on robust context binding (i.e., $M = \mathsf{Encode}(m, \mathsf{ectx}^{(e)})$) coupled with strict nonce and deadline enforcement. We abstract base-layer mechanics as standard trust assumptions: we assume secure consensus and finality on both source ($\So{}$) and target ($\T{}$) chains, alongside the correct execution of the target-chain verifier. The governance administrator is trusted to install
epoch contexts consistent with the finalized governance records and the specified election and weighting rules.
For audit confidentiality, $\mathcal{A}$ obtains fewer than $t$ distinct decryption shares per refresh period. We assume authenticated private share delivery~\cite{wang2024trustmis} and timely
erasure of obsolete shares.
Under these conditions, system liveness is conditional: certificate generation requires accumulating the weight threshold $T^{(e)}$ prior to expiration.

\subsection{Design Goals}
$\sysname$ aims to achieve the following properties:
\begin{itemize}[leftmargin=*, nosep]
\item \textbf{Dynamic governance.} The system should support evolving DID and VC states and update committee membership, signer weights, cryptographic keys, and    verification parameters across epochs.

\item \textbf{Verifiable authorization.} Any accepted certificate should be attributable to the same eligible signer subset that meets (i) the weighted threshold and (ii) the policy predicate.

\item \textbf{Accountable selection privacy.}
Selection proofs and encrypted audit tags should protect signer identities beyond what public certificate fields reveal~\cite{wang2024cryptgraph}. Authorized audit opening should provide publicly verifiable evidence of signer identities without false attribution.

\item \textbf{Efficient verification.}
The core certificate should remain constant-size
independent of the number of selected signers, while target-domain verification should avoid performing any per-signer signature checks.

\end{itemize}

\section{\sysname\  Design}\label{method_did}
\begin{figure}[!t]
\centering
\includegraphics[width=1.0\linewidth]{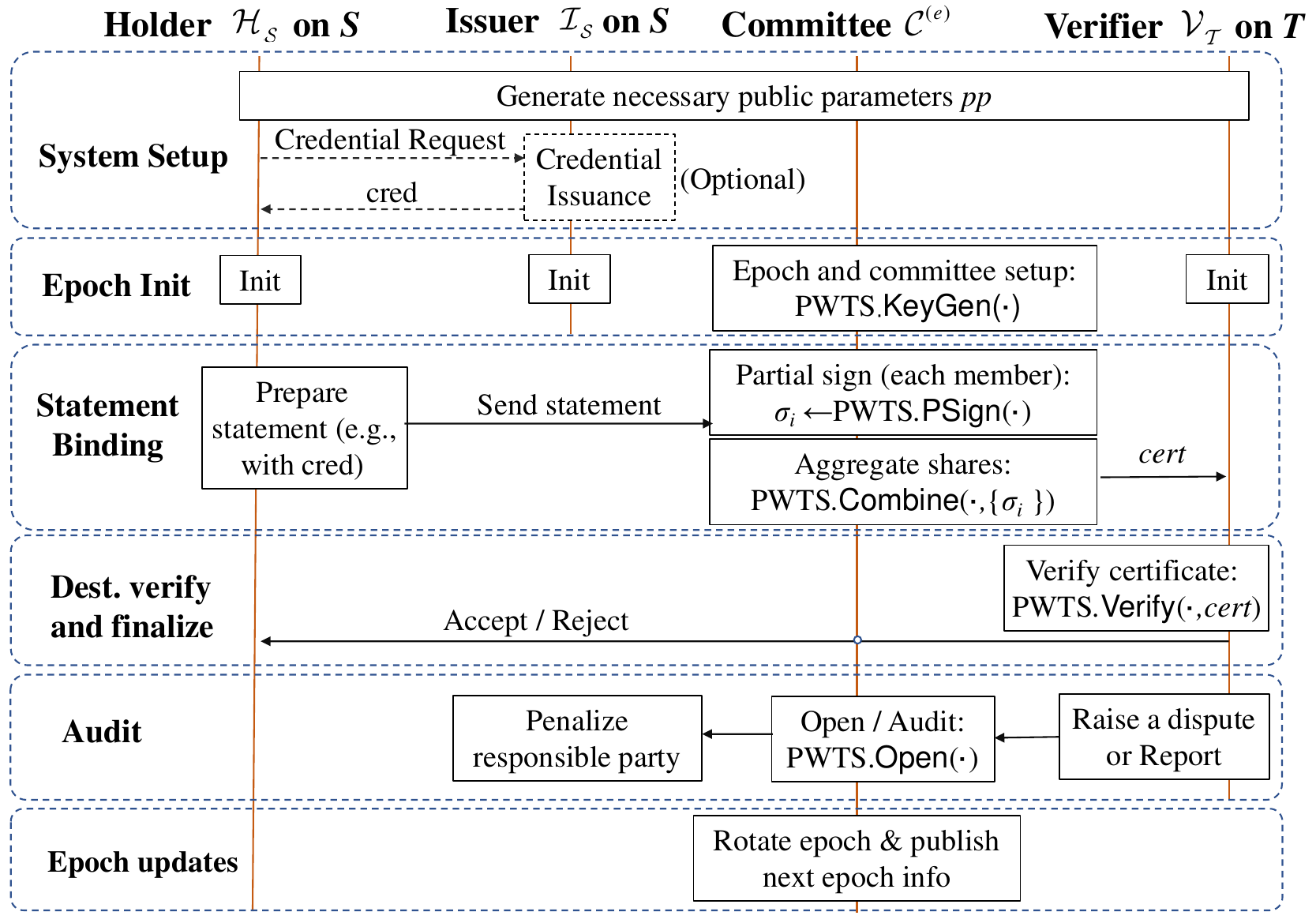}
\caption{The $\sysname$ workflow.}
\label{fig_2}
\end{figure}

Unlike traditional asset bridges, $\sysname$ enables cross-chain verification and enforcement of finalized DID and credential states through committee certificates. We first present $\PWTS$ as a building block that binds signatures, weights, and policy compliance to the same signer subset under an epoch context. We then describe the protocol workflow, including source-state validation, target-chain verification, and audit opening, as illustrated in Fig.~\ref{fig_2}.

\subsection{Predicate-Weighted Threshold Signatures (\PWTS)}\label{pwts}
An aggregate signature alone does not establish
that its signers satisfy the epoch-specific
eligibility, weight, and policy requirements.
To address this gap, $\PWTS$ uses a succinct selection proof to bind the aggregate signature and public key, selected weight, policy compliance, and audit commitment to the same eligible signer subset.

\subsubsection{Definition}  
Let the epoch context be $\mathsf{ectx}^{(e)} = \bigl( e, com^{(e)},  T^{(e)}, \mathsf{pid}^{(e)} \bigr)$, where $com^{(e)}$ is the roster root, $\mathbf{pk}^{(e)} = (pk_1, \ldots, pk_n)$ are the BLS public keys, $\mathbf{w}^{(e)}=(w_1^{(e)},\ldots,w_n^{(e)})$ are the public VTI-derived weights, $T^{(e)}$ is the approval threshold, and $\mathsf{pid}^{(e)}$ identifies the policy predicate $\mathsf P^{(e)}$. The public roster committed by $\mathsf{com}^{(e)}$ provides member keys, weights, and metadata for signing, aggregation, and auditing.

\begin{myDef}[Predicate-Weighted Threshold Signature ($\PWTS$)]
A $\PWTS$ scheme consists of the PPT algorithms
$
\Pi_{\PWTS}
=
(\Setup,\KeyGen,\PSign,\Combine,\Verify,\Open).
$
For request context $q$, its bound message $m$,
and epoch context $\mathsf{ectx}^{(e)}$, a valid certificate attests to the existence of a selector $\mathbf b\in\{0,1\}^n$ such that:
(i) the selected weight satisfies
  $\langle\mathbf w^{(e)},\mathbf b\rangle\ge T^{(e)}$;
(ii) every selected key belongs to the roster committed by $com^{(e)}$;
(iii) every selected member satisfies
  $\mathsf P^{(e)}(\mathsf{meta}_i^{(e)},q)=1$; 
and (iv) the aggregate signature, aggregate public key, weight, and audit evidence are derived from that same selector.
\end{myDef}

\subsubsection{Construction} \label{pwts_cons}
We combine PoP-secured BLS multisignatures with a standard succinct NIZK system and a verifiable public-key encryption scheme $ \mathsf{VEnc}
=(\mathsf{EKeyGen},\Enc,\Dec,
 \mathsf{ProveDec},\mathsf{VerifyDec}).
$

For message $m$, define the context-bound signing input
$M=\mathsf{Encode}(m, \mathsf{ectx}^{(e)})$.
All signing, aggregation, verification, and auditing operations use the same value $M$.
The roster root $com^{(e)}$ is the Merkle commitment to the ordered leaves $L_i^{(e)} = H \bigl( \textsf{"leaf"} \parallel e \parallel i \parallel pk_i \parallel w_i^{(e)} \parallel \mathsf{meta}_i^{(e)} \parallel \mathsf{pid}^{(e)} \bigr)$.
Let $mp_i^R$ denote the Merkle path of $L_i^{(e)}$ under $com^{(e)}$, checked by the verification predicate $\mathsf{MV}$, and let $\MerkleRoot([\cdot]^{\mathrm{sort}})$ denote the Merkle root of a canonically sorted list.

\textbf{Selection Relation.} The public statement is
$stmt_{\sel} = \bigl(q,m,\mathsf{ectx}^{(e)},\sigma,g_\mu,T',A_{\aud}\bigr)$, 
and the private witness is
$wit_{\sel} = \left( \mathbf{b}, \left\{ pk_i, w_i^{(e)}, \mathsf{meta}_i^{(e)}, mp_i^R, \widetilde{\sigma}_i, tag_i, r_i \right\}_{b_i=1} \right)$.
Let $S = \{i \in [n] \mid b_i = 1\}$ denote the subset selected by the binary indicator $\mathbf{b} \in \{0,1\}^n$. The relation $\mathcal R_{\sel}(stmt_{\sel},wit_{\sel})=1$ holds iff:
\begin{equation}
\label{eq:sel-relation}
\begin{aligned}
    & T'=\sum_{i \in S}w_i^{(e)} \ge T^{(e)} \;\land\; g_\mu=\prod_{i \in S}pk_i \;\land\;  \sigma = \prod_{i \in S} \widetilde{\sigma}_i \;\land \\
    & \forall i \in S: e(g,\widetilde{\sigma}_i)
  =e(pk_i,H_1(M)) \land\;
  \mathsf P^{(e)}(\mathsf{meta}_i^{(e)},q)=1 \\
    & \qquad \quad \land\; \mathsf{MV}\bigl(
com^{(e)},L_i^{(e)},mp_i^R\bigr)=1 \;\land \\
    & \forall i \in S: tag_i = \Enc_{pk_A}(i\parallel pk_i\parallel H(M)\parallel H(\widetilde\sigma_i);r_i) \\
    & \qquad \quad \land\; A_{\aud} = \MerkleRoot\big([\,H(\textsf{"aud"} \parallel tag_i)\,]_{i \in S}^{\mathrm{sort}}\big).
\end{aligned}
\end{equation}
The common selector binds all certificate components to the same eligible signers and context-bound message. The proof hides the selection witness; the public aggregate key and selected weight may nevertheless permit inference of the signer subset. The policy predicate also checks request-specific eligibility, including conflict-of-interest exclusions, using authenticated request context and roster-bound metadata. The algorithms use the installed audit public key $pk_A$
as a public parameter.

$\PWTS$ is defined by the following algorithms:

$\mathsf{Setup}(1^\kappa, n_{\max})\to pp$. 
The algorithm generates the bilinear-group parameters $pp_{\mathrm{BLS}} = (p,\mathbb G,\mathbb G_T,g,e,H_1)$ alongside collision-resistant, domain-separated hash functions. It also initializes the public parameters $pp_{\mathrm{enc}}$ for the encryption scheme and $pp_{\mathrm{zk}}$ for the NIZK backend supporting relation $\mathcal{R}_{\sel}$ up to a maximum committee size $n_{\max}$. The final output is the global parameter tuple $pp = (pp_{\mathrm{BLS}}, pp_{\mathrm{enc}}, pp_{\mathrm{zk}})$.

$\mathsf{KeyGen}(pp, n, n_{\aud}) \to \bigl(\mathbf{sk}, \mathbf{pk}, pk_{\mathrm{zk}}, vk_{\mathrm{zk}}, \allowbreak \{sk_{A,j}\}_{j=1}^{n_{\aud}}, pk_A\bigr)$.
During initialization, each member $i$ generates
a BLS key pair $(sk_i,pk_i)$ and registers $pk_i$
with a valid proof of possession~\cite{ristenpart2007pop}. 
The NIZK setup generates
$(pk_{\mathrm{zk}},vk_{\mathrm{zk}})$ for
$\mathcal R_{\sel}$. 
The initial audit committee executes a
$t$-of-$n_{\aud}$ distributed key generation (DKG)~\cite{gennaro2007secure}
to establish $pk_A$ and distributed secret shares.
Across epochs, BLS keys may change; NIZK keys
and $pk_A$ are retained, while audit shares
are proactively refreshed.

$\mathsf{PSign}(q,m,\mathsf{ectx}^{(e)},sk_i,
\mathsf{meta}_i^{(e)},mp_i^R,pk_A)$ $\to(\widetilde{\sigma}_i,aux_i)$.
Member $i$ verifies the authenticated request
context $q$ and its binding to $m$, then computes
$
M=\mathsf{Encode}(m,\mathsf{ectx}^{(e)})
$
and verifies $\mathsf{MV}
\bigl(
com^{(e)},L_i^{(e)},mp_i^R
\bigr)=1$  and $\mathsf P^{(e)}
\bigl(
\mathsf{meta}_i^{(e)},q
\bigr)=1.$ If either check fails, it returns $\bot$. Otherwise, it computes the BLS partial signature
$\widetilde{\sigma}_i=H_1(M)^{sk_i}.$
It samples randomness $r_i$ and forms the encrypted audit tag $tag_i=\Enc_{pk_A}\bigl(i\parallel pk_i\parallel H(M)\parallel H(\widetilde{\sigma}_i); r_i\bigr).$
Finally, it sets  $aux_i=\bigl(\mathsf{meta}_i^{(e)},mp_i^R,tag_i,r_i\bigr)$ and returns $\bigl(\widetilde{\sigma}_i,aux_i\bigr).$

\begin{algorithm}[t]
\caption{
$\mathsf{Combine}
(q,m,\mathsf{ectx}^{(e)},
 \{(\widetilde\sigma_i,aux_i)\}_{i\in[n]},
 pk_{\mathrm{zk}})
\to\Sigma$
}
\label{alg:combine}
\LinesNumbered

Initialize
$\mathbf b\leftarrow\mathbf0^n$,
$\sigma\leftarrow1_{\mathbb G}$,
$g_\mu\leftarrow1_{\mathbb G}$,
$T'\leftarrow0$\;

$M\leftarrow\mathsf{Encode}(m,\mathsf{ectx}^{(e)})$\;

\ForEach{received $(\widetilde\sigma_i,aux_i)$}{
  Parse $aux_i=(\mathsf{meta}_i^{(e)},mp_i^R,tag_i,r_i)$\;

\If{ $b_i=0$ $\land\;e(pk_i,H_1(M))=e(g,\widetilde\sigma_i)$
$\land\;
\mathsf{MV}(com^{(e)},L_i^{(e)},mp_i^R)=1$
$\land\;
\mathsf P^{(e)}(\mathsf{meta}_i^{(e)},q)=1$ 
$\land\;
tag_i =
\mathsf{Enc}_{pk_A}
\bigl(i\parallel pk_i\parallel H(M)
\parallel H(\tilde{\sigma}_i);r_i\bigr)$
}{
    $b_i\leftarrow1$\;
    $\sigma\leftarrow\sigma\cdot\widetilde\sigma_i$\;
    $g_\mu\leftarrow g_\mu\cdot pk_i$\;
    $T'\leftarrow T'+w_i^{(e)}$\;
  }
}

$S\leftarrow\{i\in[n]\mid b_i=1\}$\;

\If{$T'<T^{(e)}$}{
  \Return $\bot$\;
}

$A_{\aud} \leftarrow \MerkleRoot\big([\,H(\textsf{"aud"} \parallel tag_i)\,]_{i \in S}^{\mathrm{sort}}\big)$\;

$stmt_{\sel}\leftarrow\bigl(q,m,\mathsf{ectx}^{(e)},\sigma,g_\mu,T',A_{\aud}\bigr)$\;

$wit_{\sel}\leftarrow\left( \mathbf b, \left\{ pk_i,w_i^{(e)},\mathsf{meta}_i^{(e)},mp_i^R, \widetilde{\sigma}_i,tag_i,r_i \right\}_{b_i=1} \right)$\;

$\Pi_{\sel}\leftarrow
\mathsf{ZK.Prove}
(pk_{\mathrm{zk}},stmt_{\sel},wit_{\sel})$\;

\Return
$\Sigma\leftarrow
(\sigma,g_\mu,T',\Pi_{\sel},A_{\aud})$\;
\end{algorithm}

$\mathsf{Combine}(q,m,\mathsf{ectx}^{(e)},
\{(\widetilde{\sigma}_i,aux_i)\}_{i\in[n]},
pk_{\mathrm{zk}})\to\Sigma$.
An untrusted combiner validates the received responses, aggregates the valid ones, and generates the selection proof, as detailed in Algorithm~\ref{alg:combine}.

$\mathsf{Verify}(q,m,\Sigma,\mathsf{ectx}^{(e)},vk_{\mathrm{zk}})\to\{0,1\}$. The verifier accepts only if the weight, request-binding, selection-proof, and aggregate-signature checks in Algorithm~\ref{alg:verify} all pass.

\begin{algorithm}[t]
\caption{
$\mathsf{Verify}
(q,m,\Sigma,\mathsf{ectx}^{(e)},vk_{\mathrm{zk}})
\to\{0,1\}$
}
\label{alg:verify}
\LinesNumbered

Parse
$\Sigma=(\sigma,g_\mu,T',\Pi_{\sel},A_{\aud})$\;

\If{$T'<T^{(e)}$}{
  \Return $0$\;
}
Parse $q=(\mathsf{ds},\mathsf{hdr},h_{ctx},\mathsf{pld})$\;

\If{$m\neq H(\mathsf{ds}\parallel\mathsf{hdr}
\parallel h_{ctx}\parallel H_0(\mathsf{pld}))$}{
    \Return $0$\;
}

$M\leftarrow\mathsf{Encode}(m,\mathsf{ectx}^{(e)})$\;

$stmt_{\sel}\leftarrow
(q,m,\mathsf{ectx}^{(e)},\sigma,g_\mu,T',A_{\aud})$\;

\If{
$\mathsf{ZK.Verify}
(vk_{\mathrm{zk}},stmt_{\sel},\Pi_{\sel})\neq1$
}{
  \Return $0$\;
}

\If{$e(g_\mu,H_1(M))\neq e(g,\sigma)$}{
  \Return $0$\;
}

\Return $1$\;
\end{algorithm}

$\mathsf{Open} \bigl( m,\mathsf{ectx}^{(e)},\Sigma, \{sk_{A,j}\}_{j\in\mathcal{S}_{\aud}}, \mathcal L_{\aud} \bigr) \to \bigl( \mathcal D,  \{\pi_i^{\Open}\}_{i\in\mathcal D} \bigr)$.
An auditing quorum $\mathcal{S}_{\aud}$ (where $\vert{}\mathcal{S}_{\aud}\vert{} \ge t$) parses 
$
\Sigma=(\sigma,g_\mu,T',\Pi_{\sel},A_{\aud})
$
and verifies
$
A_{\aud}
=
\MerkleRoot
\left(
[\,H(\textsf{"aud"}\parallel tag)\,]
_{tag\in\mathcal L_{\aud}}^{\mathrm{sort}}
\right).
$
It then computes
$
M=\mathsf{Encode}(m,\mathsf{ectx}^{(e)}).
$
For each $tag\in\mathcal L_{\aud}$, the committee uses the key shares $\{sk_{A,j}\}_{j\in\mathcal{S}_{\aud}}$ to output a tuple $(i,pk_i,h_M,h_{\sigma})$, and computes a publicly verifiable decryption proof $\pi_i^{\Open}$.
An opening is accepted only if the decryption proof is valid, $pk_i$
matches member $i$ in the epoch roster, and $h_M=H(M)$. It returns the set $\mathcal D$ of opened signer indices and the corresponding decryption proofs.

While the epoch roster, VTI-derived weights, and
governance metadata are public, the selection proof
and encrypted audit tags protect the selection witness subject to information revealed by the public certificate. The combiner still observes the received member responses.
Section~\ref{sec:pwts-security} analyzes the security of $\PWTS$.

\subsection{\sysname\ Construction}
We now detail the $\sysname$ workflow, which securely synchronizes identity states across chains using epoch-bound $\PWTS$ certificates.

\textbf{Epochs.}
Time is divided into epochs $e=0,1,2,\cdots$. Committee membership, weights, and verification parameters are updated at epoch boundaries according to the VTI-based governance mechanism described in Section~\ref{method_game}.

\textbf{Cross-chain identity state transitions.}
$\sysname$ propagates DID lifecycle operations (registration, update, and deactivation), issuer-authorization changes, and credential-status updates (revocation and policy roots) from $\So{}$ to $\T{}$. Only compact commitments and status metadata are anchored on-chain; full credentials remain off-chain.

\textbf{Source-state verification assumption.}
Committee members validate each cross-chain request against a finalized state of the source chain $\So{}$, identified by $h_{ctx}$, such as a finalized block hash, height, or checkpoint. The requester provides a
state proof $\pi_{\textsf{state}}$ that allows the committee to verify the relevant DID, issuer, or credential-status facts at that state. Such proofs can be instantiated using Merkle or MPT proofs together with a light client or checkpoint mechanism for source-chain finality.
We assume this verification interface.

\subsubsection{Protocol Workflow}
\label{subsec:phases}
\textbf{(1) System setup.} At bootstrap, $\sysname$ runs $pp\leftarrow\PWTS.\Setup(1^\kappa,n_{\max})$ and publishes the resulting parameters for all epochs, where $\kappa$ is the security parameter and $n_{\max}$ bounds the committee size supported by the NIZK relation.

\textbf{(2) Epoch initialization.} 
At the start of epoch $e$, the committee is formed
as described in Section~\ref{subsec:committee-layer}.
For the initial epoch, $\PWTS.\KeyGen$ establishes
the BLS, NIZK, and audit keys.
In subsequent epochs, members generate or reuse BLS keys and register their public keys $pk_i$ with valid proofs of possession (PoPs). Previously exposed keys remain counted toward
the adversarial weight while valid.
Each registered key is assigned a VTI-derived weight $w_i^{(e)}$  according to Eq.~\eqref{eq:voting-weight} and public governance metadata $\mathsf{meta}_i^{(e)}$.

The controller publishes the roster root $com^{(e)}$ over the leaves $L_i^{(e)}$ defined in Section~\ref{pwts_cons} and submits $\mathsf{ectx}^{(e)}$ with the verification and audit parameters. The target contract checks the administrator authorization before installing them. The target verifier accepts certificates only against this installed context.

\textbf{(3) Source-state binding and signing.} 
Let $\mathsf{stmt}$ specify the operation type and
arguments under $\mathsf{pid}^{(e)}$. It defines a
source-state condition and, for state updates, a
target-chain transition $\tau$.
Let $\mathsf{auth}$ contain authenticated requester,
issuer, and affiliation bindings. We set
$\mathsf{pld}=\mathsf{Encode}(\mathsf{stmt},\mathsf{auth})$
and $c=H_0(\mathsf{pld})$.

Committee members verify the statement against the finalized source snapshot $h_{ctx}$ using $\pi_{\mathsf{state}}$.
The target maintains a minimum source height $b_{\min}$, updated monotonically from authenticated finalized updates. At acceptance, it requires the authenticated snapshot height $b(h_{ctx}) \geq b_{\min}$.
Let $\mathsf{ds}$ domain-separate the source chain, target chain, and
target verifier, and let $\mathsf{hdr}$ contain the epoch number,
request nonce, and deadline. Define the request context
$q=(\mathsf{ds},\mathsf{hdr},h_{ctx},\mathsf{pld})$. The $\PWTS$ message is
$
m=H\bigl(\mathsf{ds}
\parallel\mathsf{hdr}
\parallel h_{ctx}
\parallel c
\bigr).
$

Each committee member $i$ computes
$(\widetilde{\sigma}_i,aux_i)
\leftarrow\PWTS.\PSign\bigl(
q,m,\mathsf{ectx}^{(e)},sk_i,
\mathsf{meta}_i^{(e)},mp_i^R,pk_A
\bigr).$ Any untrusted combiner can compute
$ \Sigma\leftarrow\PWTS.\Combine
\left(q,m,\mathsf{ectx}^{(e)},\{(\widetilde{\sigma}_i,aux_i)\}_{i\in\C{}^{(e)}}, pk_{\mathrm{zk}}\right).$
The combiner publishes the audit-tag list off-chain, indexed by $A_{\mathrm{aud}}$.

These bindings prevent certificate reuse across payloads, source snapshots, epochs, or target contexts.  Target-side nonce and state checks prevent exact-request replay.

\textbf{(4) Target-chain verification.}
Given $(q,m,\Sigma)$, the target-chain verifier loads the installed
epoch context $\mathsf{ectx}^{(e)}$ referenced by the request header
and runs
$
\PWTS.\Verify
\bigl(
q,m,\Sigma,\mathsf{ectx}^{(e)},vk_{\mathrm{zk}}
\bigr).
$
Verification checks the request binding, selection proof
$\Pi_{\sel}$, and aggregate BLS signature under $g_\mu$. The selection proof binds $A_{\mathrm{aud}}$ to the certified signer subset, so the target verifies the certificate without processing individual audit tags. The target also verifies the operation-specific predicate proof against the certified request and source snapshot.
Upon acceptance, the verifier either returns a verdict on the certified DID, issuer-authorization, or credential-status condition at $h_{ctx}$, or executes a predefined deterministic transition
$\tau$ on $\T{}$ after checking its consistency
with the certified payload and applicable
operation-specific validity rules.

\textbf{(5) Audit opening.}
During the post-execution audit window $\Delta^{(e)}$, auditors retrieve the off-chain audit-tag list $\mathcal{L}_{\mathrm{aud}}$ upon dispute.
$\PWTS.\Open$ checks its commitment against $A_{\mathrm{aud}}$ before threshold opening.
A quorum $\mathcal{S}_{\aud}$ ($|\mathcal{S}_{\aud}| \ge t$) collaboratively runs
$
(\mathcal D,\{\pi_i^{\Open}\}_{i\in\mathcal D}) \leftarrow \PWTS.\mathsf{Open} \bigl( m,\mathsf{ectx}^{(e)},\Sigma,\{sk_{A,j}\}_{j\in\mathcal{S}_{\aud}},\mathcal L_{\aud} \bigr).
$
Here, $\ge t$ auditors provide partial decryption shares backed by zero-knowledge proofs ($\pi_i^{\Open}$), allowing public verification that the opened identities strictly match the committed $A_{\aud}$ without framing honest members. 
Since opening only identifies signers, the governance
layer evaluates dispute evidence before applying
penalties and updating VTI.

\textbf{(6) Epoch update.}
At each epoch transition, the protocol updates VTI states according to Eq.~\eqref{eq:vti-update}, forms the candidate pool $\mathcal Q^{(e)}$ via Eq.~\eqref{eq:candidate-pool}, elects $\mathcal C^{(e)}\subseteq\mathcal Q^{(e)}$ using public randomness $\mathrm{seed}^{(e)}$, assigns weights via Eq.~\eqref{eq:voting-weight}, and determines $T^{(e)}$. The audit committee $\mathcal{S}_{\aud}^{(e)}$ runs dynamic proactive secret sharing~\cite{herzberg1995proactive,wang2025privacy} to refresh the audit key shares and hand them to the incoming audit committee without reconstructing the audit secret. Members then register their epoch-$(e+1)$ BLS public keys with valid PoPs. The controller submits $\mathsf{ectx}^{(e+1)}$
with the audit parameters. The target contract checks administrator authorization and requires the new epoch to immediately follow the installed epoch before applying the update.

\section{VTI-Based Committee Governance}
\label{method_game}
This section presents VTI-based committee governance and analyzes incentives for honest participation. We quantify the cost of corrupting rational members and derive a sufficient condition under which the attack value cannot finance a threshold-enabling coalition.

\subsection{State Evolution}\label{subsec:vti}
\paragraph{State Initialization} 
Each registered participant $i$ maintains a VTI
state $X_i^{(e)}\in[0,1]$, initialized to zero
upon registration. The initial committee is
established independently of VTI-based election.

\paragraph{Events and Policy}
Let $\mathcal{E}_i^{(e)}$ denote the finalized epoch-$e$ governance events attributable to participant $i$. 
Such events include authenticated committee responses, verified non-voting candidate contributions, completed endorsements, malformed responses, equivocation evidence, and validated audit outcomes. Routine DID and credential operations generate no trust evidence.

Let $\theta^{(e)}$ denote the public governance policy installed for epoch $e$. This policy specifies the governance rules, including the VTI reward and penalty schedules, decay factor, candidate threshold, committee weighting rule, participation reward, and slashable bond requirements. 

\paragraph{VTI Increment} Given the event ledger $\mathcal{E}_i^{(e)}$ and the installed policy $\theta^{(e)}$, the realized VTI increment for participant $i$ is defined as:
\begin{equation}
\Delta_{\theta^{(e)}}(i,\mathcal{E}_i^{(e)})
=
R_{\theta^{(e)}}(i,\mathcal{E}_i^{(e)})
-
P_{\theta^{(e)}}(i,\mathcal{E}_i^{(e)}),
\label{eq:vti-increment}
\end{equation}
where $R_{\theta^{(e)}}(\cdot) \geq 0$ and $P_{\theta^{(e)}}(\cdot) \geq 0$ are the deterministic reward and penalty functions. Because these functions take only finalized, authenticated logs as inputs, the resulting increment is publicly computable and globally verifiable. 

\paragraph{State Update} The VTI state evolves as
\begin{equation}
X_i^{(e+1)}
=
\begin{cases}
X_i^{(e)},
& \mathcal{E}_i^{(e)}=\emptyset,\\[2pt]
\operatorname{clip}_{[0,1]}
\left(
(1-\lambda)X_i^{(e)}
+
\Delta_{\theta^{(e)}}(i,\mathcal{E}_i^{(e)})
\right),
& \mathcal{E}_i^{(e)}\neq\emptyset.
\end{cases}
\label{eq:vti-update}
\end{equation}
Here, $\lambda\in(0,1)$ discounts the existing VTI when an authenticated governance event triggers an update.

\subsection{Committee Formation}\label{subsec:committee-layer}
\paragraph{Candidate Pool Formation}
At the beginning of epoch $e$, the protocol forms the candidate pool
\begin{equation}
\mathcal{Q}^{(e)} = \left\{ i \in \mathcal{N}^{(e)} \mid X_i^{(e)} \geq X_{\min} \land D_i^{(e)} \geq d_{\min} \right\},
\label{eq:candidate-pool}
\end{equation}
where $\mathcal{N}^{(e)}$ is the set of actively registered members, $X_{\min}$ is the required VTI threshold, and $d_{\min}$ is the minimum slashable deposit. Before committee admission, registered participants may perform non-voting validation tasks. Contributions verified against finalized source-state evidence are credited to their VTI via Eq.~\eqref{eq:vti-update}, allowing participants to meet the eligibility threshold without prior committee membership.

\paragraph{Weight Allocation}
Given public randomness $\mathrm{seed}^{(e)}$, the protocol elects
$\mathcal{C}^{(e)}\subseteq\mathcal{Q}^{(e)}$ with member weights
\begin{equation}
w_i^{(e)}
=
w_{\min}
+
\log\left(1+\eta X_i^{(e)}\right),
\label{eq:voting-weight}
\end{equation}
where base weight $w_{\min}>0$ ensures minimum voting power, scaling factor $\eta>0$ tunes VTI impact, and the logarithm prevents weight concentration. %

\subsection{Dynamic Endorsement Game}
\label{subsec:endorsement-game}
For a cross-chain request $q$, let
$\mathsf{Conf}^{(e)}(q)$ denote the members whose authenticated
application roles or affiliations create a direct conflict of
interest, including the issuer and requester involved in $q$.
The request-eligible committee is
\begin{equation}
\mathcal{C}_q^{(e)}
=
\mathcal{C}^{(e)}
\setminus
\mathsf{Conf}^{(e)}(q).
\label{eq:request-committee}
\end{equation}
The conflict set is derived from the typed request, attested role bindings, and the epoch affiliation registry rather than from unauthenticated requester-supplied metadata.

If the total weight of this conflict-free committee falls below the required approval threshold $T^{(e)}$, the protocol returns $\bot$ rather than compromising security.

\paragraph{Behavioral Model} The request-eligible committee is partitioned as $\mathcal{C}_q^{(e)}
=
\mathcal{B}_q^{(e)}
\mathbin{\dot\cup}
\mathcal{R}_q^{(e)}
\mathbin{\dot\cup}
\mathcal{G}_q^{(e)}$,
where Byzantine members $\mathcal{B}_q^{(e)}$ may deviate arbitrarily~\cite{chen2023fedward}, rational members $\mathcal{R}_q^{(e)}$ maximize their discounted utility, and genuine members $\mathcal{G}_q^{(e)}$ strictly follow the protocol.

Let the total Byzantine weight be $W_B^{(e)}(q) = \sum_{i\in\mathcal{B}_q^{(e)}}w_i^{(e)}$. We assume $W_B^{(e)}(q)<T^{(e)}$, so the adversary must recruit rational weight to reach the threshold.

\paragraph{Strategy Space} For a given request $q$, each rational member $i\in\mathcal{R}_q^{(e)}$ chooses an action $a_i^{(e)}\in\{\mathsf{H},\mathsf{L},\mathsf{M}\}$, where $\mathsf{H}$ denotes honest verification, $\mathsf{L}$ denotes omission, and $\mathsf{M}$ denotes malicious endorsement. 
Since omission cannot be reliably attributed in an asynchronous
network without authenticated receipts, the protocol does not slash
a member for action $\mathsf{L}$. Such a member receives neither the
current participation reward nor a positive VTI event. Separately
verifiable liveness requirements may additionally affect its
eligibility in subsequent epochs.

\paragraph{Utility Formulation}
Let $\Phi_i^{(e)}(x)$ denote member $i$'s expected discounted future governance payoff given next-epoch VTI $x$, conditioned on the current public state:
\begin{equation}
\Phi_i^{(e)}(x)
=
\mathbb{E}
\left[
\sum_{k=1}^{\infty}
\delta^{k-1}R_i^{(e+k)}
\;\middle|\;
X_i^{(e+1)}=x
\right],
\label{eq:continuation-value}
\end{equation}
where $\delta\in(0,1)$ is the discount factor and
$R_i^{(e+k)}$ includes future committee-selection and participation rewards. Public state dependence is omitted for clarity.

For a single endorsement request, we simplify Eq.~\eqref{eq:vti-increment} into the action-specific scalars $\Delta_\mathsf{H}^{(e)}$ and $P_\mathsf{M}^{(e)}$.
Let the action-specific VTI state transition functions be
\begin{equation}
\begin{aligned}
F_\mathsf{H}^{(e)}(x) &= \operatorname{clip}_{[0,1]} \left((1-\lambda)x+\Delta_\mathsf{H}^{(e)}\right),\\
F_\mathsf{L}^{(e)}(x) &=x,\\
F_\mathsf{M}^{(e)}(x) &= \operatorname{clip}_{[0,1]} \left((1-\lambda)x-P_\mathsf{M}^{(e)}\right),
\end{aligned}
\label{eq:action-transitions}
\end{equation}
where $\Delta_\mathsf{H}^{(e)}\geq0$ is the VTI reward for an
authenticated valid response, while $P_\mathsf{M}^{(e)}\geq0$ is
the penalty applied after an attributable malicious response~\cite{long2024fedcl}.

Let $r_i^{(e)}\geq0$ be the monetary reward for an accepted honest response, $c_i^{(e)}>0$ the verification and communication cost, and $D_i^{(e)}\geq0$ the member's slashable deposit.  Let $\rho_q^{(e)}\in[0,1]$ denote the probability of obtaining valid dispute evidence. Since $\mathsf{Open}$ is deterministic, $\rho_q^{(e)}$ captures evidence availability rather than attribution uncertainty.
The utility of honest participation combines immediate net profit with the discounted continuation value:
\begin{equation}
U_i^{(e)}(\mathsf{H})
=
r_i^{(e)}
-
c_i^{(e)}
+
\delta
\Phi_i^{(e)}
\left(
F_\mathsf{H}^{(e)}(X_i^{(e)})
\right).
\label{eq:honest-utility}
\end{equation}

With no immediate payoff or VTI update, omission
yields only the discounted continuation value:
\begin{equation}
U_i^{(e)}(\mathsf{L})
=
\delta
\Phi_i^{(e)}
\left(
F_\mathsf{L}^{(e)}(X_i^{(e)})
\right).
\label{eq:lazy-utility}
\end{equation}

Suppose the adversary offers member $i$ a success-contingent bribe $b_i\geq0$. If the invalid endorsement is attributed, the member loses its deposit $D_i^{(e)}$ and its VTI follows $F_\mathsf{M}^{(e)}$; otherwise, its VTI remains unchanged. The utility of malicious participation is: 
\begin{equation}
\begin{aligned}
U_i^{(e)}(\mathsf{M};b_i)
={}& b_i-\rho_q^{(e)}D_i^{(e)}
+\delta(1-\rho_q^{(e)})
\Phi_i^{(e)}(X_i^{(e)}) \\
&+\delta\rho_q^{(e)}
\Phi_i^{(e)}\!\left(
F_{\mathsf{M}}^{(e)}(X_i^{(e)})
\right).
\end{aligned}
\label{eq:malicious-utility}
\end{equation}

To ensure a rational member voluntarily participates, honest verification must satisfy the individual rationality (IR) constraint $U_i^{(e)}(\mathsf{H}) > U_i^{(e)}(\mathsf{L})$. Expanding this inequality requires:
\begin{equation}
r_i^{(e)}
-
c_i^{(e)}
+
\delta
\left[
\Phi_i^{(e)}
\left(F_\mathsf{H}^{(e)}(X_i^{(e)})\right)
-
\Phi_i^{(e)}
\left(F_\mathsf{L}^{(e)}(X_i^{(e)})\right)
\right]
>0.
\label{eq:participation-condition}
\end{equation}

To corrupt member $i$, the bribe $b_i$ must satisfy $U_i^{(e)}(\mathsf{M};b_i) \geq U_i^{(e)}(\mathsf{H})$. Thus, we require $b_i \geq \beta_i^{(e)}(q)$, defined as:
\begin{equation}
\begin{aligned}
\beta_i^{(e)}(q)
=
\Bigg[\,
&\underbrace{r_i^{(e)}-c_i^{(e)}}_{\text{Forgone profit}}
+
\underbrace{\rho_q^{(e)}D_i^{(e)}}_{\text{Slashing penalty}}\\
&+
\underbrace{
    \begin{aligned}
    \delta\Big(
    &\Phi_i^{(e)}\big(F_\mathsf{H}^{(e)}(X_i^{(e)})\big)
    -
    (1-\rho_q^{(e)})\Phi_i^{(e)}(X_i^{(e)})\\
    &-
    \rho_q^{(e)}\Phi_i^{(e)}\big(F_\mathsf{M}^{(e)}(X_i^{(e)})\big)
    \Big)
    \end{aligned}
}_{\text{Future reputational loss}}
\,\Bigg]_{+},
\end{aligned}
\label{eq:minimum-bribe}
\end{equation}
where $[\cdot]_{+}=\max\{\cdot,0\}$.
This follows from
$U_i^{(e)}(\mathsf{M};b_i)
=U_i^{(e)}(\mathsf{M};0)+b_i$,
which gives
$\beta_i^{(e)}(q)
=[U_i^{(e)}(\mathsf{H})
-U_i^{(e)}(\mathsf{M};0)]_{+}$.

\paragraph{Minimum Corruption Cost}
To forge an endorsement, the adversary must supplement its inherent Byzantine weight $W_B^{(e)}(q)$ by corrupting a rational coalition $S$ to reach the approval threshold $T^{(e)}$.  We define $\mathfrak{F}_q^{(e)}$ as the family of all feasible rational coalitions that can fulfill this requirement:
\begin{equation}
\mathfrak{F}_q^{(e)}
=
\left\{
S\subseteq\mathcal{R}_q^{(e)}
\ \middle|\
W_B^{(e)}(q)
+
\sum_{i\in S}w_i^{(e)}
\geq T^{(e)}
\right\},
\label{eq:feasible-coalitions}
\end{equation}
The adversary chooses the cheapest coalition, so the minimum corruption cost for $q$ is:
\begin{equation}
C_{\mathrm{corr}}^{(e)}(q)
=
\min_{S\in\mathfrak{F}_q^{(e)}}
\sum_{i\in S}\beta_i^{(e)}(q).
\label{eq:corruption-cost}
\end{equation}
If $\mathfrak{F}_q^{(e)}=\emptyset$, we set $C_{\mathrm{corr}}^{(e)}(q)=+\infty$.

\section{Security Analysis} \label{sec:secure}

\subsection{Security Analysis of \PWTS}\label{sec:pwts-security}
All $\PWTS$ guarantees are defined relative to the context-bound message $M=\mathsf{Encode}(m,\mathsf{ectx}^{(e)})$.

\begin{myTheo}[Correctness of $\PWTS$]\label{th:pwts_correctness}
Let $pp\leftarrow\Setup(1^\kappa,n_{\max})$ and
$(\mathbf{sk},\mathbf{pk},pk_{\mathrm{zk}},vk_{\mathrm{zk}},
 \{sk_{A,j}\}_{j=1}^{n_{\aud}},pk_A)
\leftarrow\KeyGen(pp,n,n_{\aud})$ be honestly generated. Fix a request context $q$, its correctly bound
message $m$, an epoch context $\mathsf{ectx}^{(e)}$,
and a subset $S\subseteq[n]$ satisfying $
\sum_{i\in S}w_i^{(e)}\ge T^{(e)}.
$
Suppose that, for every $i\in S$,
$
\mathsf{MV}\bigl(com^{(e)},L_i^{(e)},mp_i^R\bigr)=1 $
and
$\mathsf P^{(e)}(\mathsf{meta}_i^{(e)},q)=1,
$
and that
$
(\widetilde{\sigma}_i,aux_i)
\leftarrow
\PSign(q,m,\mathsf{ectx}^{(e)},sk_i,
       \mathsf{meta}_i^{(e)},mp_i^R,pk_A)
$
is honestly generated. Then, for
$
\Sigma\leftarrow
\Combine\!\left(
q,m,\mathsf{ectx}^{(e)},
\{(\widetilde{\sigma}_i,aux_i)\}_{i\in S},
pk_{\mathrm{zk}}
\right),
$
we have
$
\Pr\!\left[
\Verify(q,m,\Sigma,\mathsf{ectx}^{(e)},vk_{\mathrm{zk}})=1
\right]
\ge 1-\negl(\kappa).
$
Moreover, if the audit-tag list used by $\Open$ is exactly the list
committed by $A_{\aud}$, then $\Open$ recovers precisely the signer
set $S$, except with negligible probability.
\end{myTheo}

\begin{IEEEproof}
We prove correctness of $\PWTS$ by showing that any honestly generated certificate passes all checks in $\mathsf{Verify}$.

For every $i\in S$, BLS correctness gives $e(pk_i,H_1(M))=e(g,H_1(M)^{sk_i})=e(g,\widetilde{\sigma}_i)$, so all honest responses pass the checks in $\Combine$. The resulting values satisfy $\sigma=\prod_{i\in S}\widetilde{\sigma}_i$, $g_\mu=\prod_{i\in S}pk_i$, and $T'=\sum_{i\in S}w_i^{(e)}\ge T^{(e)}$, and bilinearity gives $e(g_\mu,H_1(M))=\prod_{i\in S}e(pk_i,H_1(M))=e(g,\sigma)$.

The honest selector, roster paths, metadata, signature shares, audit
tags, and encryption randomness form a valid witness for
$\mathcal R_{\sel}$. NIZK completeness therefore implies that
$\Pi_{\sel}$ is accepted except with negligible probability.
Consequently, $\Verify$ accepts.

Finally, correctness of encryption and verifiable decryption implies
that $\Open$ decrypts every committed tag to the corresponding
$(i,pk_i,H(M),H(\widetilde{\sigma}_i))$. The checks on the epoch
roster and $H(M)$ exclude entries belonging to another member,
message, or epoch context.

\end{IEEEproof}

\begin{myTheo}[Security of $\PWTS$]
\label{thm:pwts-security}
Assume that the PoP-secured BLS multisignature is EUF-CMA secure;
the hash functions and roster commitment are collision resistant;
the NIZK for $\mathcal R_{\sel}$ is complete, zero-knowledge, and knowledge sound; $\mathsf{VEnc}$ is IND-CPA secure against coalitions of fewer than $t$ auditors, with sound publicly verifiable decryption;  and all encodings are unambiguous and domain separated. Then $\PWTS$ provides:
\begin{enumerate}[leftmargin=*,nosep]
    \item \emph{Certificate unforgeability}: an accepting certificate
    requires valid partial signatures from a policy-compliant subset
    whose total weight reaches the epoch threshold.

    \item \emph{Same-subset soundness}: every accepting certificate
    binds the aggregate signature and public key, weight, memberships,
    policy witnesses, and audit tags to one selector $\mathbf b$.

    \item \emph{Selection-witness privacy}: the proof and encrypted
    audit tags reveal nothing beyond the public statement and its
    inherent leakage.

    \item \emph{Audit security}: an authorized auditor quorum can recover
    the committed signers and publicly prove their identities, while
    no PPT adversary can attribute a tag to another member, message,
    or epoch except with negligible probability.
\end{enumerate}
\end{myTheo}

\begin{IEEEproof}
We prove the security properties of $\PWTS$ in turn.

\textbf{Certificate unforgeability.}
Suppose that an adversary outputs $\Sigma^*=(\sigma^*,g_\mu^*,T'^*,\Pi_{\sel}^*,A_{\aud}^*)$ such that $\Verify(q^*,m^*,\Sigma^*,\mathsf{ectx}^{(e^*)},vk_{\mathrm{zk}})=1$, where $q^*$ is correctly bound to $m^*$. Knowledge soundness of the NIZK yields a witness for $\mathcal R_{\sel}$ containing a subset $S^*$ and partial signatures $\{\widetilde{\sigma}_i^*\}_{i\in S^*}$ such that $\sigma^*=\prod_{i\in S^*}\widetilde{\sigma}_i^*$, $g_\mu^*=\prod_{i\in S^*}pk_i$, $T'^*=\sum_{i\in S^*}w_i^{(e^*)}\ge T^{(e^*)}$, and $e(pk_i,H_1(M^*))=e(g,\widetilde{\sigma}_i^*)$ for every $i\in S^*$, where $M^*=\mathsf{Encode}(m^*,\mathsf{ectx}^{(e^*)})$.
The same witness proves that every selected key belongs to the
committed roster and satisfies the active policy. Therefore, an
accepting certificate without the required valid partial signatures
would either violate NIZK knowledge soundness, forge the underlying
BLS multisignature, or break roster/hash binding. PoP-secured key
registration excludes rogue-key attacks.

\textbf{Same-subset soundness.}
All certificate components appear in the same statement of
$\mathcal R_{\sel}$ and are constrained by the same selector
$\mathbf b$. In particular, aggregation, roster membership, policy satisfaction, partial-signature validity, and audit-tag formation are all enforced for exactly the indices with $b_i=1$.
Consequently, combining a signature from one subset, a weight sum
from another, or policy and audit evidence from a third would produce
a false statement for $\mathcal R_{\sel}$. Acceptance of such a
certificate would contradict NIZK soundness or the binding of the
underlying commitments. Context binding through $M$ likewise prevents
components from different messages or epochs from being spliced.

\textbf{Selection-witness privacy.}
By zero knowledge, $\Pi_{\sel}$ can be simulated from its public statement without revealing the selector, Merkle paths, metadata witnesses, signature shares, or encryption randomness. IND-CPA security hides the plaintexts of the audit tags from any coalition of fewer than $t$ auditors, while collision resistance prevents changing the tag list committed by $A_{\aud}$. Hence these artifacts add no efficiently extractable information beyond the public certificate.

This guarantee is leakage-relative rather than unconditional signer
anonymity: the public values $g_\mu$ and $T'$ may themselves identify
the selected subset when the committee is small or its public keys
and weights admit a uniquely enumerable combination.

\textbf{Audit security.}
Encryption correctness allows the authorized auditor quorum to recover
$(i,pk_i,H(M),H(\widetilde{\sigma}_i))$ from each committed tag.
Soundness of $\mathsf{ProveDec}$ prevents a false plaintext from being
accepted as the decryption of that tag. The roster check binds
$(i,pk_i)$ to the epoch committee, while the equality
$h_M=H(M)$ binds the opening to the audited message and context.
Finally, the Merkle-root check binds the opening operation to the
exact tag multiset committed by $A_{\aud}$. Thus a false attribution
requires breaking verifiable-decryption soundness, collision
resistance, or the binding enforced by $\mathcal R_{\sel}$.  
\end{IEEEproof}

\subsection{Security Analysis of \sysname}

\begin{myTheo}[Security of $\sysname$]
\label{thm:didbridge-security}
Assume that $\PWTS$ satisfies Theorem~\ref{thm:pwts-security};
source-state proofs are sound and bound to finalized snapshots; requester and affiliation bindings in $q$ are authenticated; epoch contexts are correctly installed through the administrator-authorized update interface;
target domains correctly enforce nonce, deadline, typing, and version rules; and committee admission and election satisfy their stated requirements. The committed audit-tag lists are retained off-chain
and remain available throughout their audit windows. Assume further that
all encodings are unambiguous, the underlying hashes are collision resistant, and adversarial signing weight remains below $T^{(e)}$.

Except with negligible probability, $\sysname$ provides:
\begin{enumerate}[leftmargin=*,nosep]
    \item \emph{State authenticity and binding}: Every valid certificate attests to a policy-compliant, finalized source state, binding its payload, snapshot, epoch, policy, weight, and audit evidence to the same signer subset.

    \item \emph{Replay and update safety}: certificates cannot be
    reused across payloads, snapshots, epochs, policies, or target
    domains, and accepted transitions satisfy the prescribed nonce,
    deadline, type, and version rules.

    \item \emph{Selection privacy and accountability}: certificates
    hide the selected members and their witnesses beyond inherent
    public leakage, while authorized auditors can identify committed
    signers with publicly verifiable proofs and without false
    attribution.

    \item \emph{Sybil resistance}: creating additional public keys
    alone cannot yield eligible committee weight.

    \item \emph{Robustness and liveness}: malformed responses or
    untrusted combiners cannot induce invalid acceptance. Moreover, valid certificates can be produced when request-eligible honest online weight reaches $T^{(e)}$, source-state evidence is available, and valid responses arrive before request expiration.
\end{enumerate}
\end{myTheo}
\begin{IEEEproof}
We establish each property separately.

\textbf{State authenticity and binding.}
Suppose that the target domain accepts $(q,m,\Sigma)$
under $\mathsf{ectx}^{(e)}$. By certificate unforgeability and knowledge
soundness of $\PWTS$, there exists a subset $S$ whose valid partial
signatures form $\Sigma$, such that $\sum_{i\in S}w_i^{(e)}\ge T^{(e)}$,
every $i\in S$ belongs to the roster committed by $com^{(e)}$, and satisfies $\mathsf P^{(e)}(\mathsf{meta}_i^{(e)},q)=1$.

Before signing, honest members verify $\pi_{\mathsf{state}}$ against
the finalized source snapshot $h_{ctx}$. Since adversarial weight is below $T^{(e)}$, an adversary cannot reach the threshold without honest participation. Soundness of the source-state proof therefore implies that the certified DID, issuer, or credential-status fact holds at the referenced source state. 
Otherwise, the adversary must forge a $\PWTS$ certificate, break the source-state proof system, or violate source-chain finality. Once the target installs a revocation update,
the check $b(h_{ctx}) \geq b_{\min}$ rejects certificates bound to earlier snapshots.

By the construction of $m$ and $M$, the signature is bound to the source and target domains, target
verifier, request header, finalized source snapshot, payload digest,
and installed epoch context. Moreover, the $\PWTS$ selection relation
jointly binds $\sigma$, $g_\mu$, $T'$, roster membership, policy
satisfaction, and $A_{\aud}$ to the same selector. Consequently,
evidence from different requests, epochs, policies, or signer subsets
cannot be combined into an accepting certificate without breaking
hash binding or $\PWTS$ same-subset soundness.

\textbf{Replay and update safety.}
Changing $h_{ctx}$, $\mathsf{hdr}$, $\mathsf{ds}$, $c$, or
$\mathsf{ectx}^{(e)}$ changes $m$ or $M$. Hence a certificate valid
for one context cannot authenticate another context without a hash
collision or signature forgery. The target contract additionally
checks the request nonce and deadline, preventing repeated execution
of the same state-changing request.

In state-update mode, the transition $\tau$ is included
in $\mathsf{stmt}$ and bound to the signed message $m$
through $c=H_0(\mathsf{pld})$, where
 $\mathsf{pld}=\mathsf{Encode}(\mathsf{stmt},\mathsf{auth})$.
The target contract checks that $\tau$ matches the
certified payload and enforces operation-specific rules.
Canonical typing prevents operation ambiguity.
For ordered states such as revocation roots, the contract
accepts only versions newer than the latest accepted one.
Together with nonce and deadline checks, these rules
prevent payload substitution, replayed execution, and
state rollback without violating the underlying
cryptographic or contract-state checks.

\textbf{Selection privacy and accountability.}
This property follows from the selection-witness privacy of $\PWTS$, relative to the public statement $(q,m,\mathsf{ectx}^{(e)},\sigma,g_\mu,T',A_{\aud})$.
Public values such as $g_\mu$ and $T'$ may reveal the
signer subset when keys and weights identify a unique
combination. The published audit-tag list also reveals its length.

The audit root $A_{\aud}$ commits to the encrypted tags of the certified subset, and $\PWTS.\Open$ provides publicly verifiable decryption proofs. Audit security therefore prevents attributing a committed tag to another member or request.

Opening establishes signer participation only. Whether an opened
member violated a governance rule must be determined separately from
the dispute evidence; silence or absence of a response is not
attributed by this mechanism.

\textbf{Sybil resistance.}
Possession of multiple BLS key pairs alone does not confer committee membership or voting weight. 
Registered keys require valid PoPs, while committee
eligibility and weight depend on admission,
deposit, and VTI requirements. Committee selection and weight allocation are performed over qualified candidates. Thus, additional keys alone cannot increase
eligible signing weight. This guarantee relies on governance admission rather than $\PWTS$ alone.

\textbf{Robustness and liveness.}
$\Combine$ discards malformed signature shares, invalid roster paths,
and policy-ineligible responses. Because the combiner is untrusted,
any party may collect the same valid responses and construct the
certificate. A malicious combiner may delay or suppress output, but
cannot make an invalid certificate pass $\Verify$.

If request-eligible honest online members have total
weight at least $T^{(e)}$, valid source-state
evidence is available, and sufficient responses
arrive before request expiration, $\PWTS$
correctness ensures that a valid certificate
can be constructed.
Thus, Byzantine members cannot block certificate
construction merely by withholding their responses.
Target-chain execution additionally requires
timely submission and chain progress.
\end{IEEEproof}

\subsection{Economic Collusion Resistance}
\label{subsec:economic-security}
Cryptographic unforgeability assumes that adversarial signing weight stays below the threshold. Economic deterrence supports this assumption by making collusion unprofitable for rational members. To formalize this deterrence, we define the security margin $\mathsf{Margin}^{(e)}(q)=C_{\mathrm{corr}}^{(e)}(q)-V_{\mathrm{attack}}(q)$, where $V_{\mathrm{attack}}(q)$ is the maximum attack value extracted from forging request $q$.

\begin{myTheo}[VTI-backed economic collusion resistance]
\label{thm:economic-collusion}
Consider request $q$ in epoch $e$. Assume that
(i) $W_B^{(e)}(q)<T^{(e)}$,
(ii) conflicting members are excluded from $\mathcal{C}_q^{(e)}$,
(iii) rational members have the member-specific quasi-linear
utilities defined above,
(iv) monitoring and slashing follow the specified model, and
(v) the adversary can allocate at most
$V_{\mathrm{attack}}(q)$ to coalition payments.
If
\begin{equation}
V_{\mathrm{attack}}(q)
<
C_{\mathrm{corr}}^{(e)}(q),
\label{eq:economic-security-condition}
\end{equation}
then no threshold-enabling rational coalition can be fully compensated
from the attack value for deviating from honest endorsement.
\end{myTheo}

\begin{IEEEproof}
Assume, toward a contradiction, that a self-financing adversary
successfully recruits rational members to forge request $q$.

Because $W_B^{(e)}(q)<T^{(e)}$, the attack must recruit some $S\in\mathfrak{F}_q^{(e)}$. Individual rationality requires $b_i\geq\beta_i^{(e)}(q)$ for each $i\in S$, so $\sum_{i\in S}b_i\geq\sum_{i\in S}\beta_i^{(e)}(q)\geq C_{\mathrm{corr}}^{(e)}(q)$ by Eq.~\eqref{eq:corruption-cost}. A self-financing adversary can allocate at most $V_{\mathrm{attack}}(q)$ to these payments, so $V_{\mathrm{attack}}(q)\geq C_{\mathrm{corr}}^{(e)}(q)$, contradicting Eq.~\eqref{eq:economic-security-condition}. Hence no threshold-enabling rational coalition can be compensated using the value obtainable from forging $q$.

\textbf{A checkable sufficient bound.}
The exact value of $C_{\mathrm{corr}}^{(e)}(q)$ is a weighted coalition-selection problem. For $\mathfrak{F}_q^{(e)}\neq\emptyset$, let $\overline{w}_q^{(e)}=\max_{i\in\mathcal{R}_q^{(e)}}w_i^{(e)}$ and $\underline{\beta}_q^{(e)}=\min_{i\in\mathcal{R}_q^{(e)}}\beta_i^{(e)}(q)$. Any threshold-enabling rational coalition contains at least $k_q^{(e)}=\lceil(T^{(e)}-W_B^{(e)}(q))/\overline{w}_q^{(e)}\rceil$ members, so $C_{\mathrm{corr}}^{(e)}(q)\geq k_q^{(e)}\underline{\beta}_q^{(e)}$. Hence $V_{\mathrm{attack}}(q)<k_q^{(e)}\underline{\beta}_q^{(e)}$ is a directly checkable sufficient condition for Theorem~\ref{thm:economic-collusion}.
\end{IEEEproof}

For applications with enforceable exposure limits,
Eq.~\eqref{eq:economic-security-condition}, equivalently $\mathsf{Margin}^{(e)}(q)>0$,
provides a criterion for setting request limits
relative to the minimum corruption cost.

\section{Experiments and Evaluation} \label{sec:results}

\subsection{Experimental Setup} 

\textbf{Experimental settings.}
We implement a cross-chain prototype of $\sysname$\footnote{\url{https://github.com/jieyin001/PACT-DID}}
across FISCO BCOS and a private Ethereum network.
The MaskID prototype\footnote{\url{https://github.com/zhijitech/MaskID}}
on FISCO BCOS serves as the source domain.
A Veramo-based verifier\footnote{\url{https://github.com/decentralized-identity/veramo}}
connected to Ethereum serves as the target-domain service.
The committee and blockchain services run on a server with two Intel Xeon E5-2680 v3 CPUs at 2.50~GHz.
The client runs on a laptop with an Intel Core i7-11800H CPU and 16~GB RAM.

Let $n$ and $k$ denote the committee size and selected
signer count, respectively. Cryptographic benchmarks use $n=k$, except in Fig.~\ref{fig:pwts-n}. Governance simulations use 1,000 participants and 32-member
committees, elected by seeded weighted sampling without replacement. We set $X_{\min}=0.4$, $w_{\min}=0.25$, $\eta=9$, and the approval threshold
to two-thirds of the committee's total weight. VTI decay, reward, and penalty are 0.02, 0.08, and 0.35,
respectively. Recovery tests additionally require $d_{\min}=8$. Cryptographic benchmarks use five repetitions, while governance simulations use 30 seeds over 500 epochs. The selection-proof benchmarks use BLS12-377 operations
within a BW6-761 Groth16 circuit, with role-based eligibility
and audit constraints enabled.
Full verification includes proof verification, message-point
binding, and installed-context checks.

\textbf{Baselines.} We evaluate cross-chain identity operations against CrossCert~\cite{tran2024crosscert},
Zecchini'23~\cite{zecchini2023building}, and
P2C2T~\cite{han2024p2c2t}.
We compare $\PWTS$ with BLS multisignatures~\cite{BDN18-asiacrypt},
CCoK~\cite{Micali2021}, and weighted multi-threshold signatures (SWMT)~\cite{IPA2023} in certificate sizes and theoretical
computational complexities.

\subsection{$\PWTS$ Performance}
\textbf{Comparison with existing schemes.} 
Table~\ref{tab:key_size} shows that $\PWTS$ achieves
constant-size certificates, as does SWMT~\cite{IPA2023}, while multisignature~\cite{BDN18-asiacrypt} and CCoK certificates~\cite{Micali2021} grow with committee size. $\PWTS$ additionally binds the aggregate key, signer weight, policy compliance, and audit commitment through a succinct selection proof, without including per-signer audit tags in the certificate. 

\begin{table}[!t]
\centering
\caption{Key, public-material, and certificate sizes.}
\label{tab:key_size}
\scriptsize
\setlength{\tabcolsep}{2pt}
\renewcommand{\arraystretch}{1.2}
\begin{tabular}{@{}lcccc@{}}
\toprule
Scheme
& \shortstack{Signing\\key}
& \shortstack{Verification\\material}
& \shortstack{Construction\\material}
& Certificate \\
\midrule
Multisig.~\cite{BDN18-asiacrypt}
& $|\mathbb F_p|$
& $n|\mathbb G_1|$
& $O(n)$
& $|\mathbb G_2|+n$ \\

CCoK~\cite{Micali2021}
& $2\kappa$
& $2\kappa$
& $O(n)$
& $O(\kappa\lambda_s\log n)$ \\

SWMT~\cite{IPA2023}
& $|\mathbb F_p|$
& $7|\mathbb G|$
& $O(n)$
& $8|\mathbb G|+|\mathbb Z|$ \\

Our $\PWTS$
& $|\mathbb F_p|$
& $|vk_{\mathrm{zk}}|+O(1)$
& $|pk_{\mathrm{zk}}|+O(n)$
& $\begin{gathered}
   |\mathbb G_1|+|\mathbb G_2|+|\mathbb F_p|\\[-2pt]
   {}+|\Pi_{\mathrm{sel}}|+|H|
   \end{gathered}$ \\
\bottomrule
\end{tabular}

\smallskip
\noindent\parbox{\columnwidth}{\scriptsize
Entries denote encoded bit lengths or asymptotic storage costs.
Here, $n$ and $k$ are the committee and selected-signer counts.
Multisig includes an $n$-bit signer bitmap.
For $\PWTS$,  verification uses the compact epoch context, while construction requires the $O(n)$ public roster. The keys $pk_{\mathrm{zk}}$ and $vk_{\mathrm{zk}}$ are circuit-dependent keys.
Certificate size excludes reusable materials and the external
$O(k)$ audit-tag list, which is accounted for separately.
}
\end{table}

\begin{table}[!t]
\centering
\caption{Theoretical computation complexity.}
\label{tab:theoretical_cost}
\resizebox{\columnwidth}{!}{
\begin{tabular}{lccccc}
\toprule
Scheme &
$\mathsf{Setup/KeyGen}$ &
$\mathsf{PSign}$ &
$\mathsf{Combine}$ &
$\mathsf{SelProof}$ &
$\mathsf{Verify}$ \\
\midrule
Multisig.~\cite{BDN18-asiacrypt}
& $O(n)$
& $O(1)$
& $O(k)$
& -- 
& $O(k)$ \\

CCoK~\cite{Micali2021}
& $O(n+\lambda_s\log n)$
& $O(1)$
& $O(n)$
& --
& $O(\lambda_s\log n)$ \\

SWMT~\cite{IPA2023}
& $O(n^2)$
& $O(1)$
& $O(k)$
& --
& $O(1)$ \\

Our $\PWTS$
& $O(n)$
& $O(1)$
& $O(k)$
& $O(k)$
& $O(1)$ \\
\bottomrule
\end{tabular}
}

\smallskip
\noindent\parbox{\columnwidth}{\scriptsize
Here, $n$ and $k$ denote the total and selected signer counts,
and $\lambda_s$ is CCoK's security parameter.
For $\PWTS$, $\mathsf{SelProof}$ checks all $k$ partial signatures;
$\mathsf{Verify}$ checks the selection proof, aggregate signature,
and context.  Audit-tag commitment checking is performed by $\mathsf{Open}$ during disputes.
}
\end{table}

Table~\ref{tab:theoretical_cost} shows that $\PWTS$ achieves constant verification cost ($O(1)$), compared with $O(k)$ for multisignatures~\cite{BDN18-asiacrypt} and $O(\lambda_s\log n)$ for CCoK~\cite{Micali2021}. Signer-dependent validation and proof generation run at
the combiner, allowing the target domain to verify
a succinct proof and an aggregate signature.

\begin{figure}[!t]
    \centering
    \subfloat[Algorithm runtime]{%
        \includegraphics[width=0.49\linewidth]
        {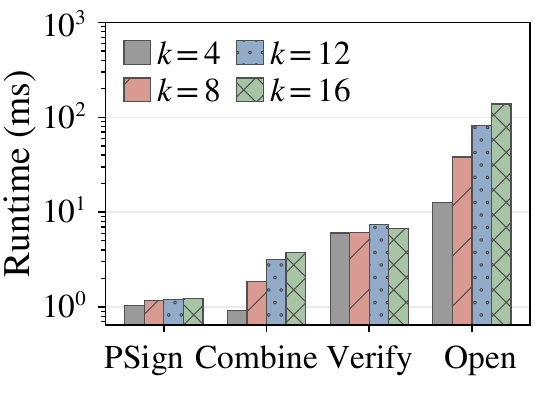}%
    }\hfill
    \subfloat[Certificate and audit sizes]{%
        \includegraphics[width=0.49\linewidth]
        {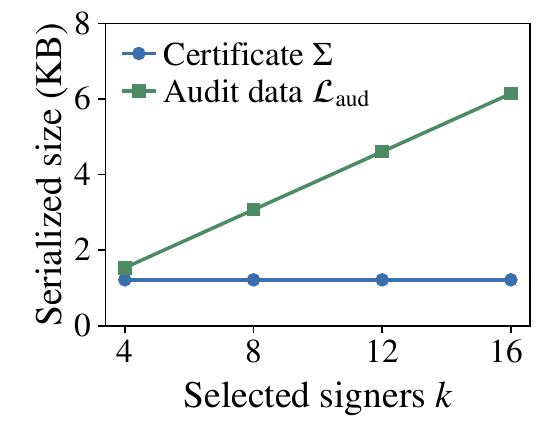}%
    }
    \caption{$\PWTS$ algorithm runtime and data sizes.}
    \label{fig:pwts_alg}
\end{figure}

\textbf{Computational and communication overhead.}
Fig.~\ref{fig:pwts_alg}(a) shows that $\PSign$ and $\Verify$ remain stable as the signer count increases. $\Verify$ measures the $\PWTS$ checks in Algorithm~\ref{alg:verify}. $\Combine$ takes longer as more signature shares are processed; selection-proof generation is measured separately. $\Open$ runs only during disputes.
Fig.~\ref{fig:pwts_alg}(b) shows that certificate size remains about 1.2\,KB and audit data grow linearly with $k$.

\begin{figure}[!t]
    \centering
    \subfloat[Proving and verification time]{%
        \includegraphics[width=0.49\linewidth]
        {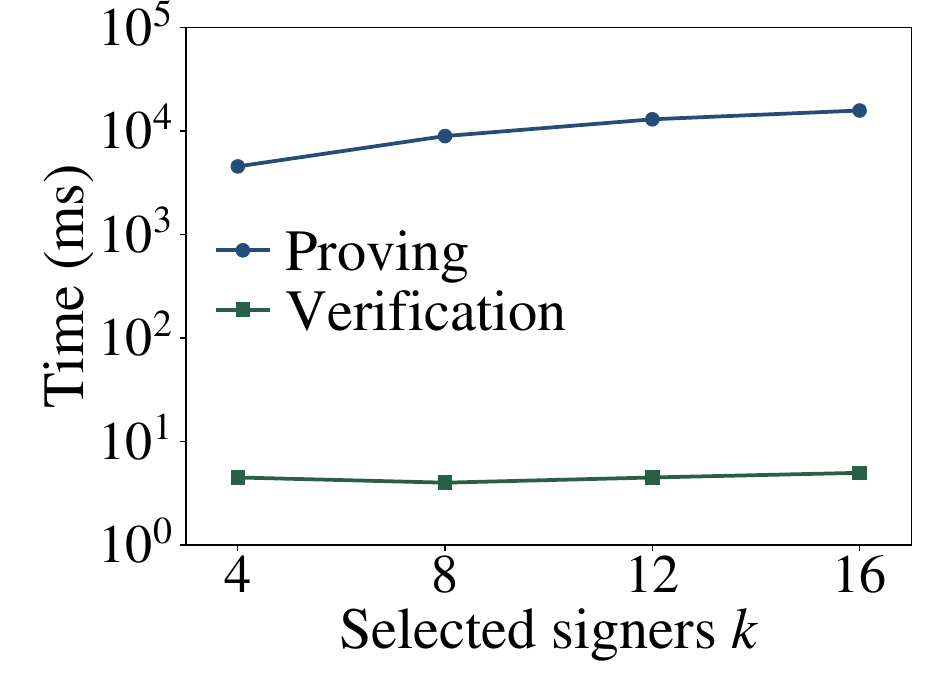}%
    }\hfill
    \subfloat[Circuit size and peak memory]{%
        \includegraphics[width=0.49\linewidth]
        {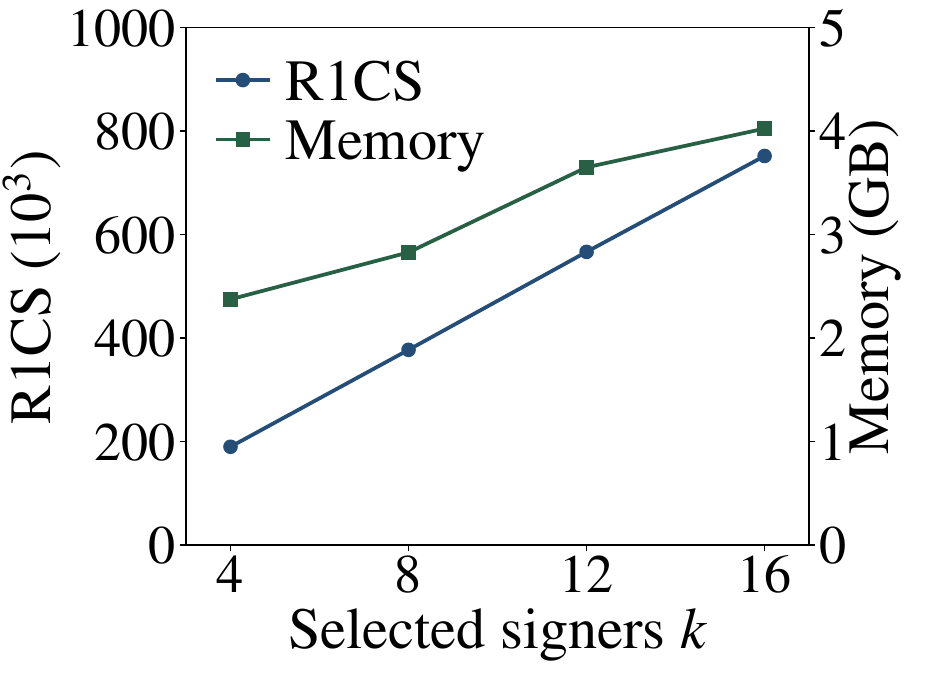}%
    }
    \caption{$\PWTS$ selection-proof costs versus signer count.}
    \label{fig:pwts}
\end{figure}

\textbf{Selection-proof costs.}
Fig.~\ref{fig:pwts}(a) shows that proving time increases with the selected-signer count, while verification remains around 4--5\,ms across the tested configurations. Fig.~\ref{fig:pwts}(b) shows approximately linear growth in R1CS constraints and increasing peak memory as $k$ grows. The per-signer checks enlarge the selection circuit, increasing proof construction time and memory usage.

\begin{figure}[!t]
    \centering
    \subfloat[Proving and verification time]{%
        \includegraphics[width=0.49\linewidth]
        {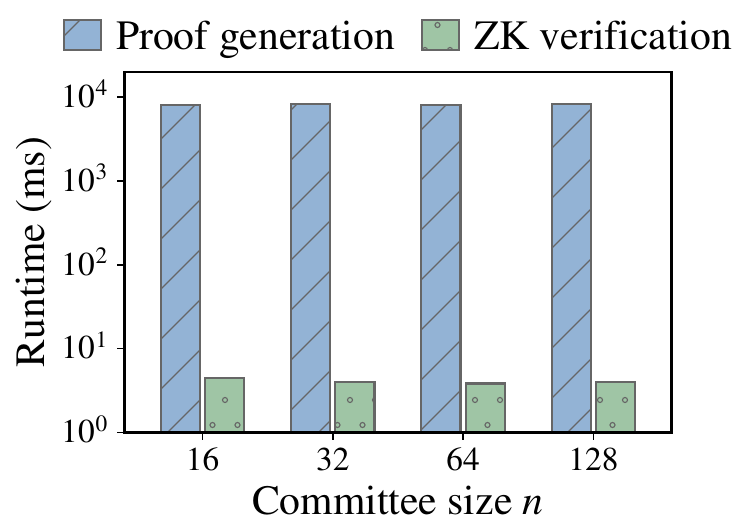}%
    }\hfill
    \subfloat[Circuit size and peak memory]{%
        \includegraphics[width=0.49\linewidth]
        {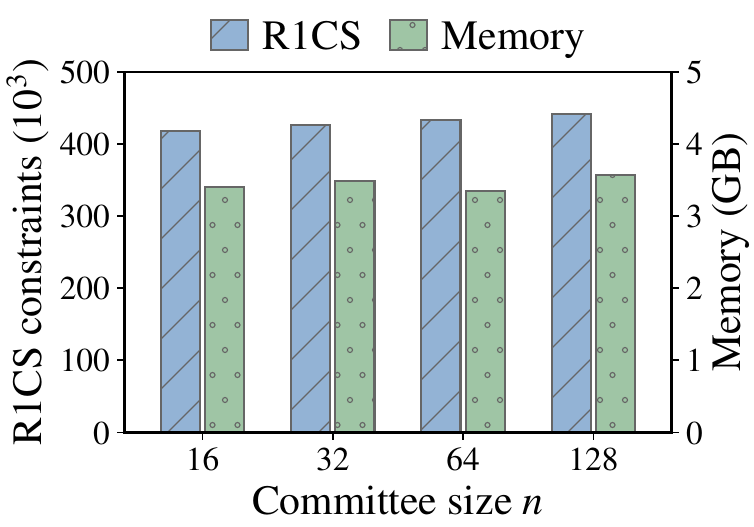}%
    }
    \caption{$\PWTS$ selection-proof costs versus committee size with $k=8$.}
    \label{fig:pwts-n}
\end{figure}

\textbf{Impact of committee size.}
Fig.~\ref{fig:pwts-n} shows that selection-proof costs
remain nearly constant as the committee size increases
from 16 to 128 with fixed $k=8$.
Fig.~\ref{fig:pwts-n}(a) shows little variation in
proving and verification times.
Fig.~\ref{fig:pwts-n}(b) shows slight circuit growth
and nearly unchanged peak memory, indicating modest
additional resource requirements for larger committees.

\subsection{Cross-Chain Identity Performance}

\begin{table}[!t]
\centering
\caption{Target-chain acceptance checks.}
\label{tab:acceptance_correctness}
\small
\renewcommand{\arraystretch}{1.12}
\setlength{\tabcolsep}{2pt}
\begin{tabular*}{\columnwidth}{@{\extracolsep{\fill}}lcccccc@{}}
\toprule
Test case & Eligible & Weight & Policy & State & Epoch & Decision \\
\midrule
Ineligible signer
& $\times$ & $\checkmark$ & $\checkmark$
& $\checkmark$ & $\checkmark$ & Reject \\
Insufficient weight
& $\checkmark$ & $\times$ & $\checkmark$
& $\checkmark$ & $\checkmark$ & Reject \\
Policy violation
& $\checkmark$ & $\checkmark$ & $\times$
& $\checkmark$ & $\checkmark$ & Reject \\
Stale state
& $\checkmark$ & $\checkmark$ & $\checkmark$
& $\times$ & $\checkmark$ & Reject \\
Old epoch
& $\checkmark$ & $\checkmark$ & $\checkmark$
& $\checkmark$ & $\times$ & Reject \\
Valid request
& $\checkmark$ & $\checkmark$ & $\checkmark$
& $\checkmark$ & $\checkmark$ & Accept \\
\bottomrule
\end{tabular*}
\vspace{2pt}

\begin{minipage}{\columnwidth}
\footnotesize
$\checkmark$: check passed; $\times$: check failed.
Weight checks the signing threshold; State and Epoch check the accepted state version and current committee epoch. Stale state is tested after a revocation update is installed on the target.
\end{minipage}
\end{table}

\begin{figure}[!t]
    \centering  
    \subfloat[Authentication latency]{    \includegraphics[width=0.485\linewidth]{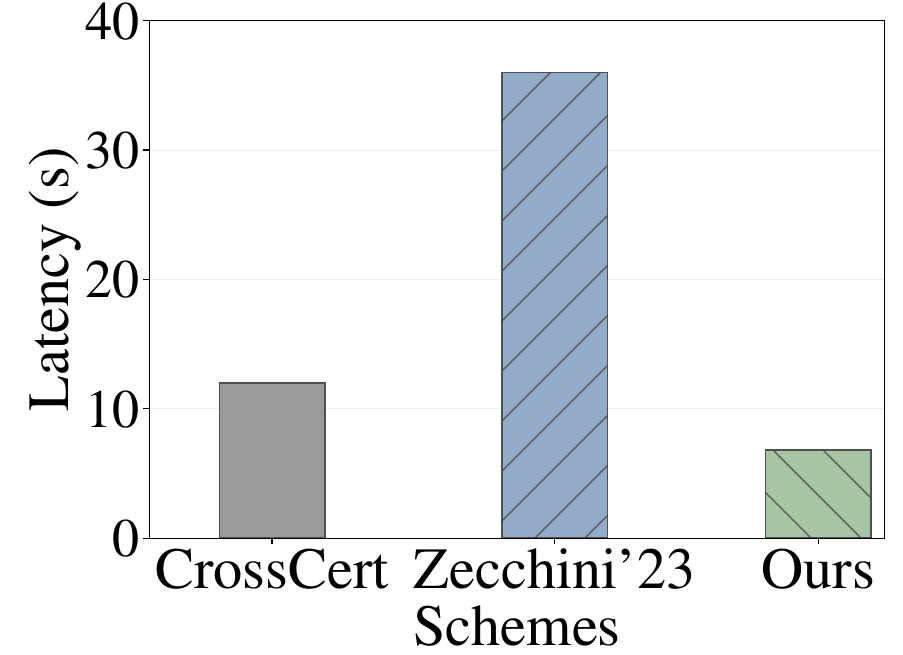}
    }
    \subfloat[Cross-chain message transfer latency]{
    \includegraphics[width=0.485\linewidth]{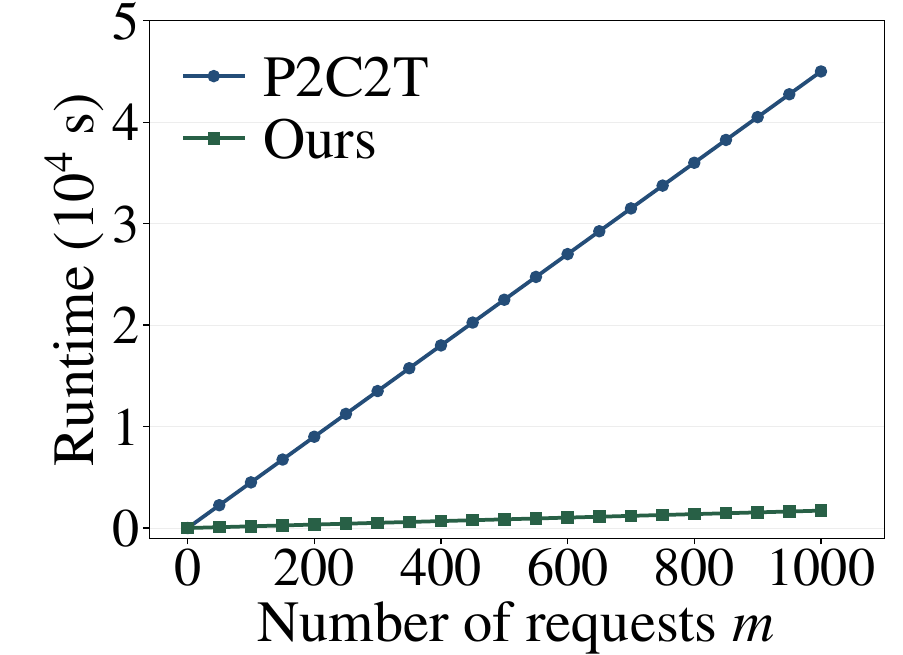}
    }  
    \caption{Cross-chain latency and runtime comparison.}
    \label{fig:didbridge_comp}
\end{figure}

\textbf{Cross-chain acceptance.}
Table~\ref{tab:acceptance_correctness} shows that the target accepts the valid request and rejects requests with ineligible signers, insufficient weight, or an unsatisfied policy. It also rejects stale certificates after installing a revocation update and certificates from a previous committee epoch.
These results confirm that acceptance enforces both authorization conditions and the state and epoch requirements installed on the target.

\textbf{Cross-chain performance comparison.} 
Fig.~\ref{fig:didbridge_comp}(a) compares online authentication latency from request submission to verification result return
under the same timing boundaries.
$\sysname$ reduces latency by approximately 43\% and 81\% relative to CrossCert~\cite{tran2024crosscert} and Zecchini'23~\cite{zecchini2023building}, respectively. In $\sysname$, the committee validates the source state, reducing target-side costs to compact certificate verification.
Fig.~\ref{fig:didbridge_comp}(b) compares cumulative processing time for cross-chain message delivery between $\sysname$ and P2C2T~\cite{han2024p2c2t}. Both curves increase approximately linearly with message count, but $\sysname$ incurs lower per-message processing costs because the target verifies a compact certificate without repeating source-state checks.

\begin{figure}[!t]
    \centering
        \subfloat[Operation computation time]{
    \includegraphics[width=0.485\linewidth]{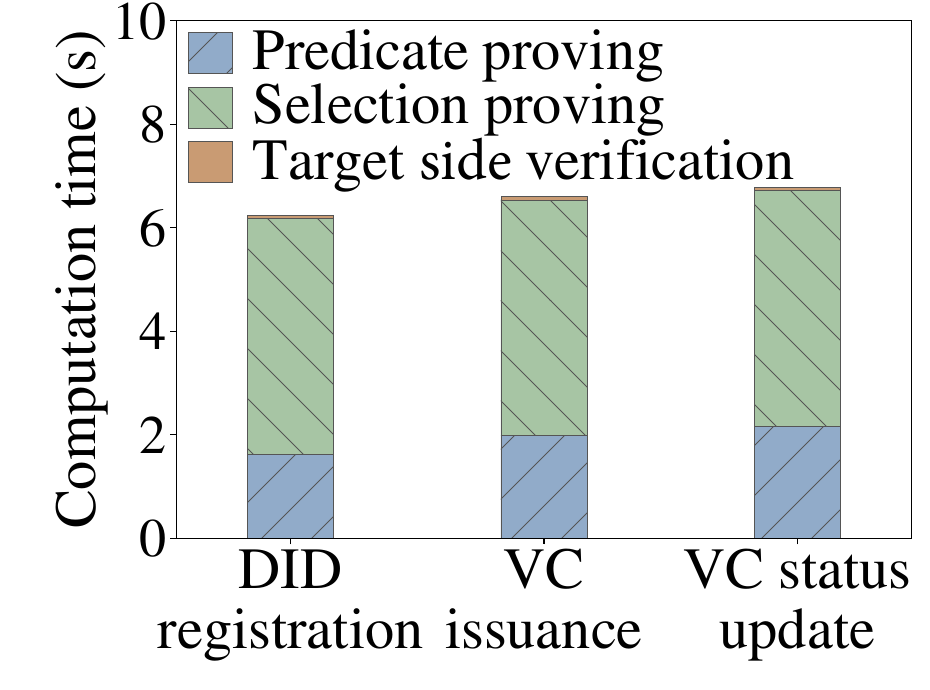}
     }    
    \subfloat[Proof generation time]{
    \includegraphics[width=0.485\linewidth]{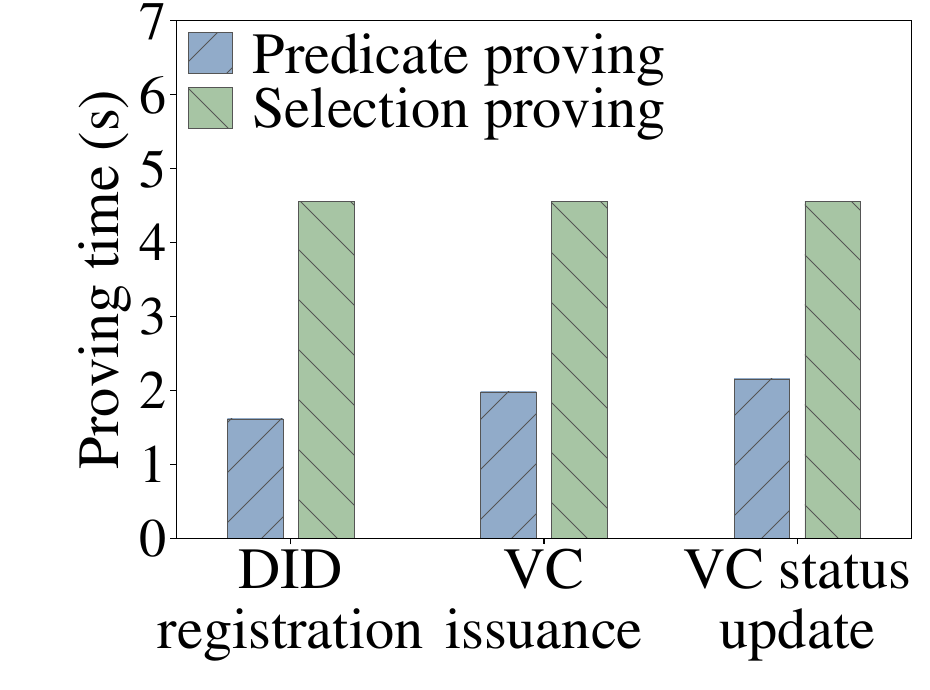}
    }

   \subfloat[Verification time]{
    \includegraphics[width=0.485\linewidth]{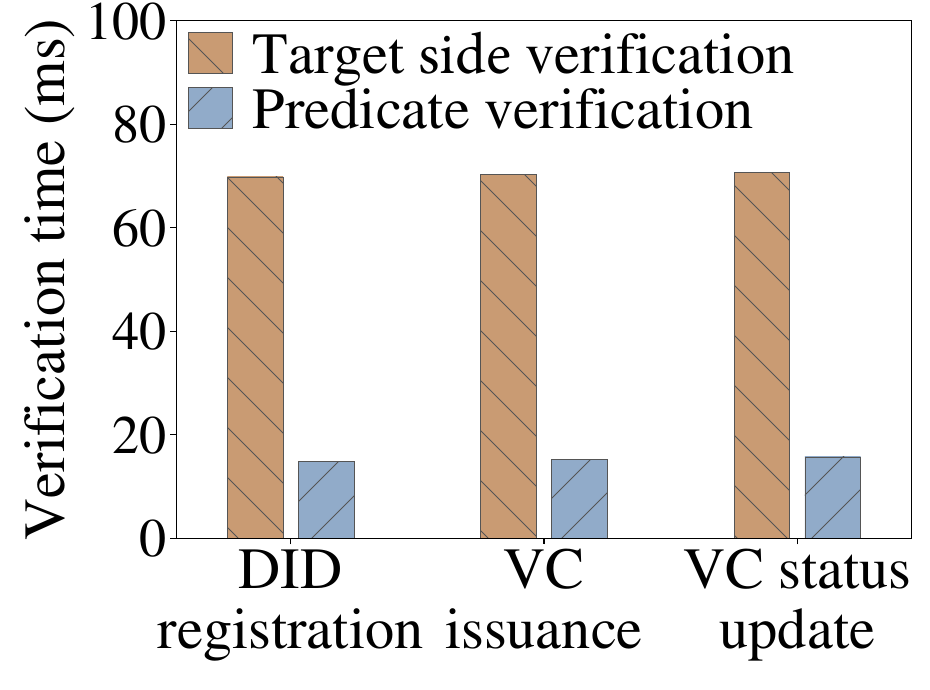}
    }
    \subfloat[Predicate circuit size]{
    \includegraphics[width=0.485\linewidth]{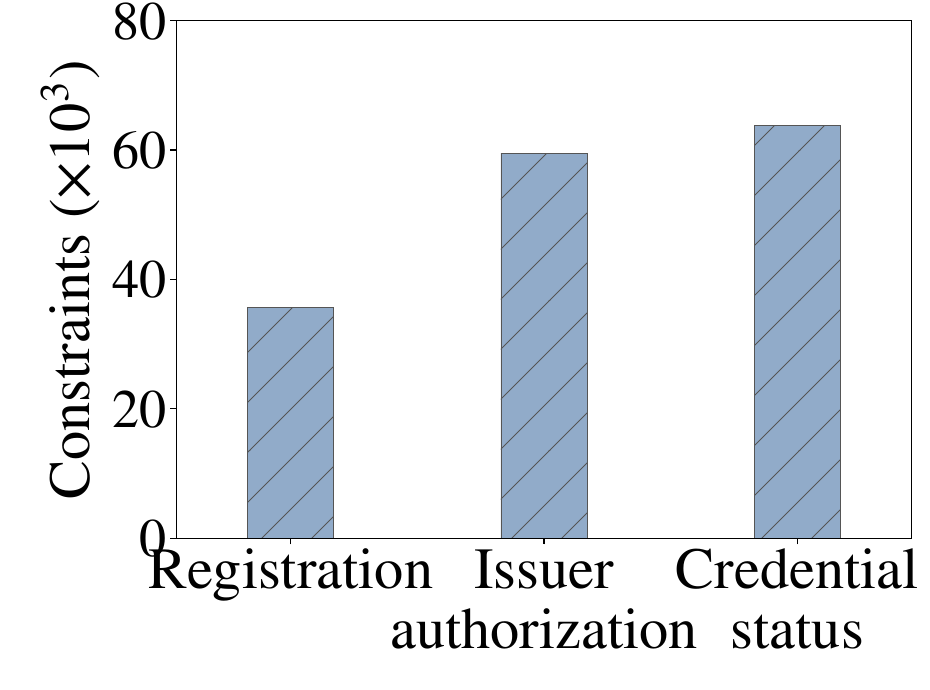}
    }    
    \caption{DID and credential operation costs.}
    \label{fig:didbridge_result}
\end{figure}

\textbf{DID and credential operation costs.} 
Fig.~\ref{fig:didbridge_result}(a) reports the computation time of DID registration, VC issuance, and VC status update with $n=k=4$ and a shared selection-circuit configuration.
The three operations exhibit similar total costs.
Fig.~\ref{fig:didbridge_result}(b) shows that selection proving dominates computation and has similar costs under this configuration.
Differences between the operations mainly arise
from predicate proving.
Fig.~\ref{fig:didbridge_result}(c) shows similar verification costs across the three operations, with predicate verification taking less than 16\,ms.
Fig.~\ref{fig:didbridge_result}(d) shows that the issuer authorization and credential status predicates require larger circuits than the registration predicate, accounting for their longer proving times. These results show that the evaluated business predicates mainly affect proof generation while maintaining similar verification overhead.

\begin{table}[!t]
\centering
\caption{Costs of Groth16 predicate circuits.}
\label{tab:predicate-cost}
\small
\setlength{\tabcolsep}{3pt}
\renewcommand{\arraystretch}{1.08}
\begin{tabular}{@{}lrrrr@{}}
\toprule
Predicate & Constraints & Prove (s) & Verify (ms) & Proof (B) \\
\midrule
$\mathcal R_{\mathsf{reg}}$
& 35,712 & 1.613 & 14.844 & 256 \\
$\mathcal R_{\mathsf{issuer\_auth}}$
& 59,450 & 1.978 & 15.231 & 256 \\
$\mathcal R_{\mathsf{cred\_status}}$
& 63,782 & 2.154 & 15.692 & 256 \\
\bottomrule
\end{tabular}
\end{table}

\begin{table}[!t]
\centering
\caption{Gas consumption of target-chain operations.}
\label{tab:evm_gas}
\renewcommand{\arraystretch}{1.15}
\begin{tabular*}{0.8\columnwidth}
{@{\extracolsep{\fill}}lr@{}}
\toprule
Operation & Gas used \\
\midrule
Initial epoch-context installation & 89,079 \\
$\PWTS$ certificate verification & 140,273 \\
State-transition validity checks & 48,350 \\
Certificate and transition verification & 167,375 \\
Epoch-context update & 37,779 \\
\bottomrule
\end{tabular*}
\end{table}

\begin{figure}[!t]
    \centering
    \subfloat[Computation cost]{
        \includegraphics[width=0.48\linewidth]{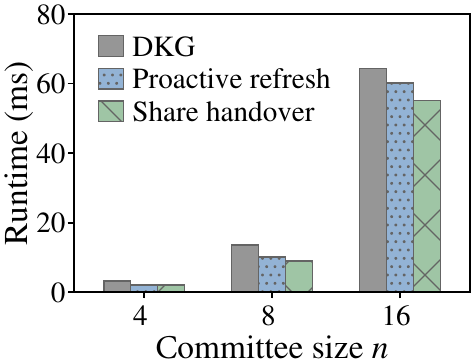}
    }
    \subfloat[Communication overhead]{
        \includegraphics[width=0.48\linewidth]{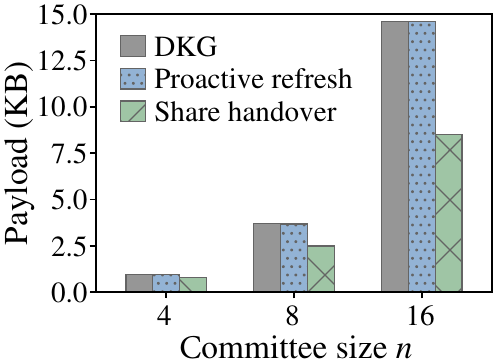}
    }
    \caption{Computation and communication costs of committee maintenance.}
    \label{fig:epoch-maintenance}
\end{figure}

\textbf{Predicate circuit costs.}
Table~\ref{tab:predicate-cost} reports the costs of the
registration, issuer-authorization, and credential-status
predicates using Groth16.
The additional checks in the issuer-authorization and
credential-status circuits increase constraint counts
and proving time.
Verifying an individual predicate proof takes less than 16\,ms, and each proof occupies 256 bytes.

\textbf{Target-chain gas cost.}
Table~\ref{tab:evm_gas}  reports gas costs for on-chain checks and state updates, excluding off-chain processing. Heavy operations (e.g., VTI updates, committee election, partial signing, and audit opening) are performed off-chain. The combined acceptance path costs 167,375 gas, while standalone certificate verification costs 140,273 gas. Audit tags remain off-chain, with only their commitment $A_{\mathrm{aud}}$ included in the on-chain certificate.

\subsection{Committee Maintenance}
\textbf{Epoch-maintenance overhead.} Fig.~\ref{fig:epoch-maintenance} evaluates committee maintenance costs.
In Fig.~\ref{fig:epoch-maintenance}(a), runtime increases with committee size as more key shares require processing, but remains below 65\,ms for all three operations at 16 members.
In Fig.~\ref{fig:epoch-maintenance}(b), communication grows with additional share exchanges, with share handover requiring smaller payloads than DKG and proactive refresh.

\begin{figure}[!t]
    \centering
    \subfloat[Participation incentive margin
    ]{
        \includegraphics[width=0.485\linewidth]
        {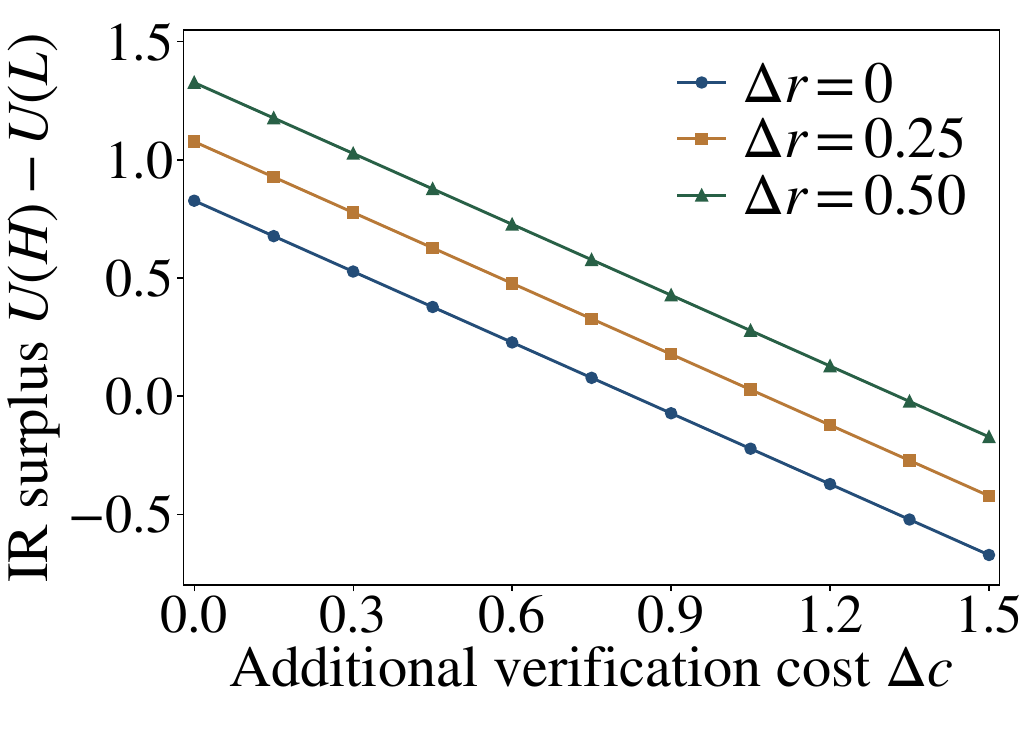}
    }
    \subfloat[Minimum individual bribe under different VTI levels]{
        \includegraphics[width=0.485\linewidth]
        {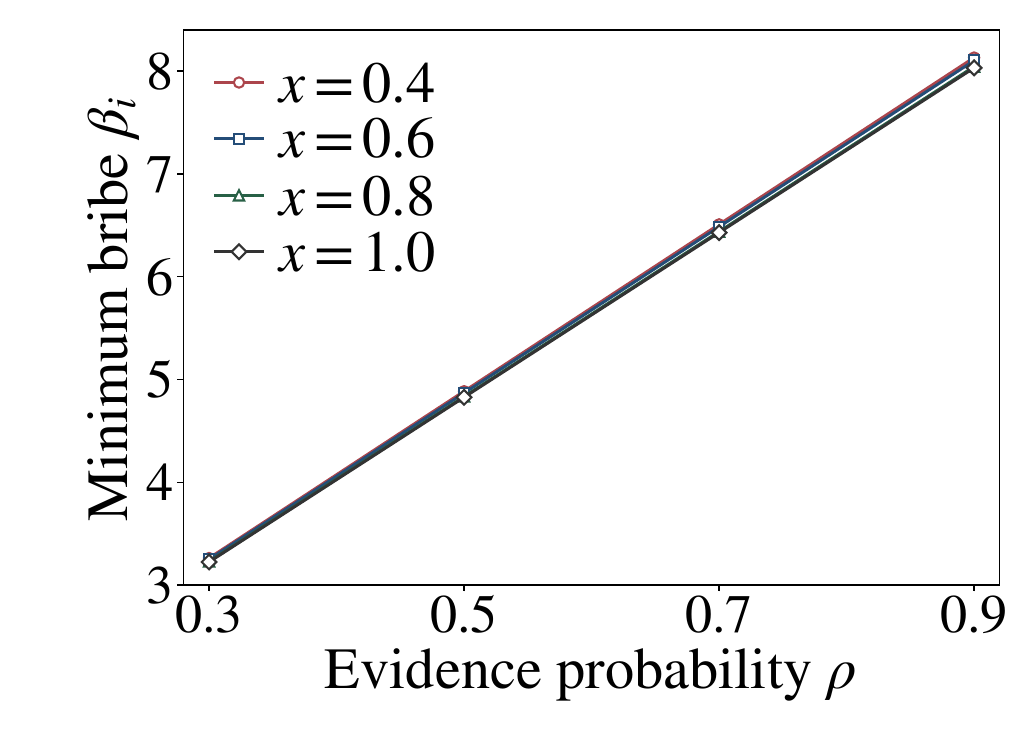}
    }
    \caption{Individual incentives and corruption prices.}
    \label{fig:game-individual}
\end{figure}

\begin{figure}[!t]
    \centering
    \subfloat[Economic attack feasibility
    ]{
        \includegraphics[width=0.47\linewidth]
        {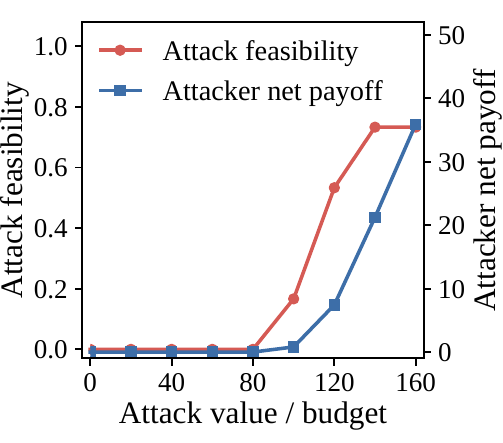}
    }
    \subfloat[Coalition corruption cost]{
        \includegraphics[width=0.47\linewidth]      {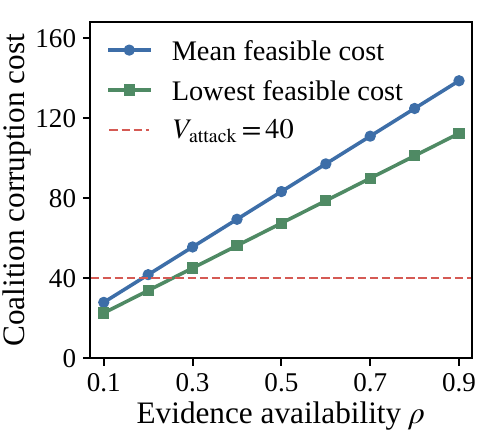}
    }
    \caption{Economic collusion resistance.}
    \label{fig:game-economic}
\end{figure}

\begin{figure}[!t]
    \centering        
       \subfloat[Dynamic committee recovery]{
    \includegraphics[width=0.48\linewidth]{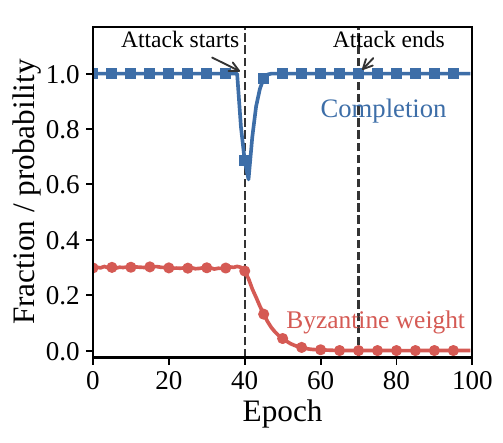}
    }
     \subfloat[Sensitivity to evidence availability]{
    \includegraphics[width=0.48\linewidth]{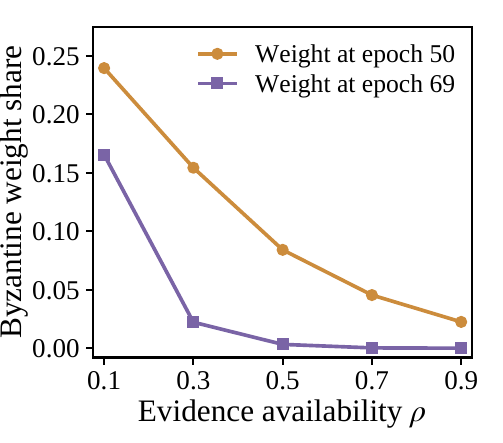}
    }    
    
    \subfloat[Effect of audit penalties]{
    \includegraphics[width=0.48\linewidth]{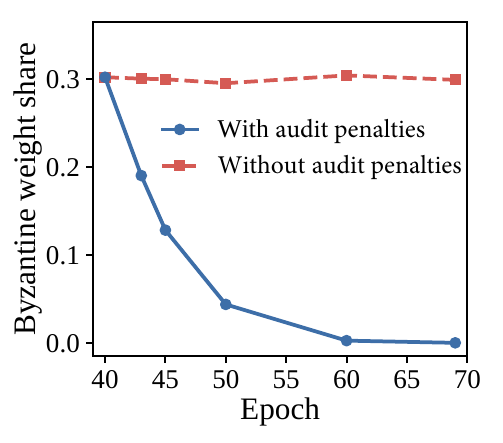}
    }
    \subfloat[Availability under node churn]{
    \includegraphics[width=0.48\linewidth]{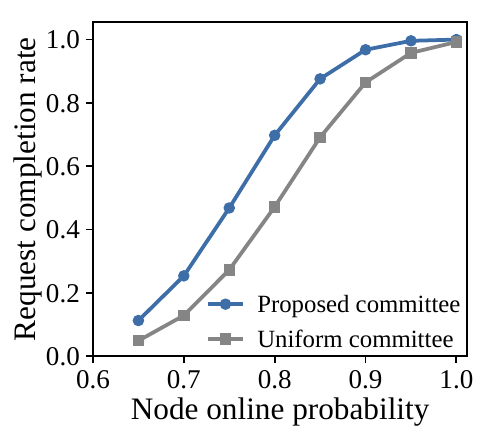}
    }
    \caption{Dynamic resilience and availability.}
    \label{fig:game-dynamic}
\end{figure}

\subsection{Dynamic Governance}

\textbf{Individual incentives and bribery costs.}
Fig.~\ref{fig:game-individual} evaluates participation
incentives and the minimum bribe required for malicious endorsement. Fig.~\ref{fig:game-individual}(a) shows that higher rewards allow honest participation to remain profitable at greater verification costs. Fig.~\ref{fig:game-individual}(b) shows that the minimum bribe more than doubles as evidence availability increases across
the tested initial VTI values, reflecting higher expected penalties for misconduct.

\textbf{Economic collusion resistance.}
Fig.~\ref{fig:game-economic} evaluates the economic cost of corrupting a threshold-satisfying coalition. Fig.~\ref{fig:game-economic}(a) shows that attack feasibility increases with the attacker's budget, as larger budgets can cover the bribery costs of more coalitions. Fig.~\ref{fig:game-economic}(b) shows that the mean coalition corruption cost increases nearly fivefold as evidence availability rises from 0.1 to 0.9, due to higher expected slashing penalties and future governance losses.

\textbf{Dynamic resilience and availability.}
Fig.~\ref{fig:game-dynamic} evaluates committee recovery under attacks and request availability under node churn. Fig.~\ref{fig:game-dynamic}(a) shows that request completion recovers to nearly 100\% by epoch 45 as evidence-triggered penalties reduce malicious members' eligibility and signing weight. Fig.~\ref{fig:game-dynamic}(b) shows that increasing evidence availability from 0.1 to 0.9 reduces the Byzantine committee weight share from 23.9\% to 2.2\% at epoch 50, enabling faster recovery. Fig.~\ref{fig:game-dynamic}(c)  shows that audit penalties reduce the Byzantine weight share to approximately 4.4\%
at epoch 50, compared with nearly 30\% without penalties. Fig.~\ref{fig:game-dynamic}(d) shows a higher request completion rate than uniform selection, with a relative improvement of 47.9\% at a node online probability of 0.8.

\section{Conclusion}\label{sec:conclusions}
We present $\sysname$, a cross-chain identity-governance framework for verifiable DID and credential lifecycle management under dynamic
committees. It maintains a per-member Verifiable Trust Index (VTI)
from publicly verifiable behavior and uses it to guide candidate
filtering and signing-weight updates. We design $\PWTS$ to bind the
same eligible signer subset to the aggregate signature, weight threshold,
and policy predicates, thereby preventing semantic splicing while
retaining a constant-size normal-path certificate. Built on VTI-driven
committee governance and $\PWTS$, $\sysname$ supports privacy-preserving
and accountable cross-chain certification of identity states. We
formally analyze its security and evaluate its cryptographic and system-level performance. Future work will explore privacy-preserving credential revocation across multiple institutions and blockchains.

\bibliographystyle{IEEEtran}
\bibliography{ref}

\appendices

\end{document}

%% file: commanddefs.tex
\newcommand{\sysname}{\textsc{DIDBridge}}

\newcommand{\C}[1]{\mathcal{C}_{#1}}

\newcommand{\Ho}[1]{\mathcal{H}_{#1}}
\newcommand{\I}[1]{\mathcal{I}_{#1}}
\newcommand{\V}[1]{\mathcal{V}_{#1}}

\newcommand{\So}[1]{\mathcal{S}_{#1}}
\newcommand{\T}[1]{\mathcal{T}_{#1}}

\newcommand{\PWTS}{\ensuremath{\textsc{PWTS}}}
\newcommand{\Setup}{\ensuremath{\mathsf{Setup}}}
\newcommand{\KeyGen}{\ensuremath{\mathsf{KeyGen}}}

\newcommand{\Open}{\ensuremath{\mathsf{Open}}}

\newcommand{\Enc}{\mathsf{Enc}}
\newcommand{\Dec}{\mathsf{Dec}}

\newcommand{\aud}{\mathrm{aud}}
\newcommand{\sel}{\mathrm{sel}}

\newcommand{\Combine}{\ensuremath{\mathsf{Combine}}}
\newcommand{\Verify}{\ensuremath{\mathsf{Verify}}}

\newcommand{\PSign}{\ensuremath{\mathsf{PSign}}}

\newcommand{\MerkleRoot}{\mathsf{MR}}

%% file: ref.bib
@ARTICLE{cao2026web3survey,
  author={Cao, Bin and Xiao, Shaohe and others},
  journal={IEEE Communications Surveys \& Tutorials},
  title={Web 3.0: A Survey on the Architectures, Enabling Technologies, Applications, and Challenges},
  year={2026},
  volume={28},
  number={},
  pages={841-881}
}

@article{schar2021defi,
  title={Decentralized Finance: On Blockchain- and Smart Contract-Based Financial Markets},
  author={Sch{\"a}r, Fabian},
  journal={Federal Reserve Bank of St. Louis Review},
  volume={103},
  number={2},
  pages={153--174},
  year={2021}
}

@misc{cosmoswhitepaper2016,
  title={Cosmos: The Internet of Blockchains},
  author={Kwon, Jae and Buchman, Ethan},
  year={2016},
  howpublished={\url{https://cosmos.network/resources/whitepaper}},
  note={White paper}
}

@inproceedings{zkbridge2022,
  title={zkbridge: Trustless cross-chain bridges made practical},
  author={Xie, Tiancheng and Zhang, Jiaheng and others},
  booktitle={Proceedings of the ACM SIGSAC Conference on Computer and Communications Security},
  pages={3003--3017},
  year={2022}
}

@misc{DIDFoundation2020,
  author={},
  year={2020, [online]},
  title={Decentralized Identity Foundation},
  note={Available: \url{https://identity.foundation} }
}

@misc{VCsmodel2019,
  author={},
  year={Nov. 2019, [online]},
  title={Verifiable credentials data model implementation report 1.0},
  note={Available: \url{https://www.w3.org/TR/vc-data-model/} }
}

@misc{arbitrumNitro2022,
  title={Arbitrum Nitro: A Second-Generation Optimistic Rollup},
  author={Bousfield, Lee and Bousfield, Rachel and  others},
  howpublished={Offchain Labs, Inc. Whitepaper},
  year={2022},
  note={Accessed: 2026-01-10},
  url={https://docs.arbitrum.io/nitro-whitepaper.pdf}
}

@inproceedings{bai2023crosschain,
  title={A Cross-Chain Identity Authentication Scheme Based on {DID}},
  author={Bai, Yirui and Liu, Zixuan  and others},
  booktitle={IEEE International Conference on Blockchain},
  pages={172--179},
  year={2023},
  month={Dec.},
  publisher={IEEE}
}

@article{xie2023cross,
  title={Cross-Chain-Based Trustworthy Node Identity Governance in Internet of Things},
  author={Xie, Tianxiu and Gai, Keke  and others},
  journal={IEEE Internet of Things Journal},
  year={2023},
  publisher={IEEE}
}

@inproceedings{zecchini2023building,
  title={Building a Cross-Chain Identity: A Self-Sovereign Identity-Based Framework},
  author={Zecchini, Marco and Sober, Michael  and others},
  booktitle={IEEE International Conference on Decentralized Applications and Infrastructures},
  pages={149--156},
  year={2023},
  month={July},
  publisher={IEEE},
  address={Athens, Greece}
}

@inproceedings{zhang2025efficient,
  title={An Efficient and Scalable Cross-Chain Identity Authentication Method Based on Improved {DID}},
  author={Zhang, Peng and Ma, Limin and Xie, Boyang and Zhang, Wei},
  booktitle={IEEE International Conference on Communications, Information System and Computer Engineering},
  pages={1190--1194},
  year={2025},
  organization={IEEE}
}

@inproceedings{RanchalPedrosa2022Trap,
  author={Alejandro Ranchal-Pedrosa and Vincent Gramoli},
  title={Trap: The Bait of Rational Players to Solve Byzantine Consensus},
  booktitle={Proceedings of the ACM Asia Conference on Computer and Communications Security},
  pages={168--181},
  publisher={ACM},
  year={2022}
}

@article{shu2026trustworthy,
  title={A Trustworthy Federated Learning Framework for Joint Privacy and Byzantine Resilience},
  author={Shu, Jiangang and Hu, Zhiping and Wang, Fuyi and He, Y. and Lu, H. and Tian, Z.},
  journal={IEEE Internet of Things Journal},
  year={2026},
  publisher={IEEE}
}

@inproceedings{desmedt1988,
  author={Yvo Desmedt},
  title={Society and Group Oriented Cryptography: A New Concept},
  booktitle={Annual International Cryptology Conference},
  series={Lecture Notes in Computer Science},
  volume={293},
  pages={120--127},
  publisher={Springer},
  year={1988}
}

@inproceedings{gennaro1996,
  author={Rosario Gennaro and Stanislaw Jarecki and Hugo Krawczyk and Tal Rabin},
  title={Robust Threshold {DSS} Signatures},
  booktitle={International Conference on the Theory and Applications of Cryptographic Techniques},
  series={Lecture Notes in Computer Science},
  volume={1070},
  pages={354--371},
  publisher={Springer},
  year={1996}
}

@inproceedings{shoup2000,
  author={Victor Shoup},
  title={Practical Threshold Signatures},
  booktitle={International Conference on the Theory and Applications of Cryptographic Techniques},
  series={Lecture Notes in Computer Science},
  volume={1807},
  pages={207--220},
  publisher={Springer},
  year={2000}
}

@inproceedings{BDN18-asiacrypt,
  author={Dan Boneh and Manu Drijvers and Gregory Neven},
  title={Compact Multi-signatures for Smaller Blockchains},
  booktitle={International Conference on the Theory and Application of Cryptology and Information Security},
  editor={Thomas Peyrin and Steven Galbraith},
  series={Lecture Notes in Computer Science},
  volume={11273},
  pages={435--464},
  publisher={Springer},
  address={Cham},
  year={2018}
}

@article{wang2024threshold,
  title={Towards Threshold Anonymous Announcement with Batch Verification for Cooperative Intelligent Transport Systems},
  author={Wang, Yanping and Zhang, Leo Yu and Zhang, Xiaosong and Wang, Xiaofen and Wang, Fuyi and Hu, Shengshan and Doss, Robin},
  journal={IEEE Transactions on Vehicular Technology},
  volume={73},
  number={12},
  pages={18173--18185},
  year={2024},
  publisher={IEEE}
}

@inproceedings{hinTS2024,
  author={Sanjam Garg and Abhishek Jain and Pratyay Mukherjee
               and Rohit Sinha and Mingyuan Wang and Yinuo Zhang},
  title={{hinTS}: Threshold Signatures with Silent Setup},
  booktitle={IEEE Symposium on Security and Privacy},
  year={2024},
  pages={3034--3052},
  publisher={IEEE}
}

@inproceedings{DynaHinTS2025,
  author={Aniket Kate and Pratyay Mukherjee
               and Samipa Samanta and Pratik Sarkar},
  title={{Dyna-hinTS}: Silent Threshold Signatures
               for Dynamic Committees},
  booktitle={Crypto Valley Conference},
  year={2025},
  pages={106--126},
  publisher={IEEE}
}

@article{PolkadotPoS,
  title={Polkadot: Vision for a Heterogeneous Multi‑Chain Framework},
  author={Web3 Foundation},
  journal={Web3 Foundation, Polkadot Whitepaper},
  year={2021},
  url={https://polkadot.network/whitepaper/},
  note={Accessed: 2023-11-12}
}

@techreport{axelar_whitepaper,
  author={Sergey Gorbunov and Georgios Piliouras and others},
  title={Axelar Network: Connecting Applications with Blockchain Ecosystems},
  institution={Axelar Network},
  year={2021},
  note={White paper, Draft 1.0},
  url={https://docs.axelar.dev/axelar_whitepaper.pdf}
}

@inproceedings{thyagarajan2022universal,
  title={Universal Atomic Swaps: Secure Exchange of Coins Across All Blockchains},
  author={Thyagarajan, Sri AravindaKrishnan and Malavolta, Giulio and Moreno-Sanchez, Pedro},
  booktitle={IEEE Symposium on Security and Privacy},
  pages={1299--1316},
  year={2022},
  publisher={IEEE}
}

@inproceedings{malavolta2019anonymous,
  title={Anonymous Multi-Hop Locks for Blockchain Scalability and Interoperability},
  author={Malavolta, Giulio and Moreno-Sanchez, Pedro and others},
  booktitle={Network and Distributed System Security Symposium},
  year={2019}
}

@article{Yin2022Bool,
  title={Bool Network: An Open, Distributed, Secure Cross‑Chain Notary Platform},
  author={Yin, Zeyuan and Zhang, Bingsheng and Xu, Jingzhong and Lu, Kaiyu and Ren, Kui},
  journal={IEEE Transactions on Information Forensics and Security},
  volume={17},
  number={12},
  pages={3465--3478},
  year={2022}
}

@inproceedings{han2024p2c2t,
  title={{P2C2T}: Preserving the Privacy of Cross-Chain Transfer},
  author={Han, Panpan and Yan, Zheng  and others},
  booktitle={IEEE Symposium on Security and Privacy},
  pages={51--51},
  year={2025},
  organization={IEEE Computer Society}
}

@inproceedings{ghosh2021dcnim,
  title={Decentralized Cross-Network Identity Management for Blockchain Interoperation},
  author={Ghosh, Bishakh Chandra and Ramakrishna, Venkatraman and others},
  booktitle={IEEE International Conference on Blockchain and Cryptocurrency},
  year={2021},
  eprint={2104.03277},
  archivePrefix={arXiv}
}

@inproceedings{xie2021crosschain,
  author={Xie, Tianxiu and Zhang, Yue  and others},
  title={Cross-Chain-Based Decentralized Identity for Mortgage Loans},
  booktitle={International Conference on Knowledge Science, Engineering and Management},
  year={2021},
  publisher={Springer},
  address={Tokyo, Japan},
  pages={619--633}
}

@inproceedings{tran2024crosscert,
  title={{CrossCert}: A Privacy-Preserving Cross-Chain System for Educational Credential Verification Using Zero-Knowledge Proof},
  author={Tran, Tuan-Dung and Minh, Phong Khuu and others},
  booktitle={International Conference on Industrial Networks and Intelligent Systems},
  year={2024}
}

@article{zhang2025csi_did,
  title={A blockchain and signature based scheme for cross-domain authentication with decentralized identity},
  author={Zhang, Zinuo and Ren, Wei and others},
  journal={Computer Standards \& Interfaces},
  volume={94},
  pages={103994},
  year={2025}
}

@inproceedings{boneh2003aggregate,
  title={Aggregate and Verifiably Encrypted Signatures from Bilinear Maps},
  author={Boneh, Dan and Gentry, Craig and Lynn, Ben and Shacham, Hovav},
  booktitle={International Conference on the Theory and Applications of Cryptographic Techniques},
  pages={416--432},
  year={2003},
  publisher={Springer}
}

@inproceedings{groth16,
  author={Jens Groth},
  title={On the Size of Pairing-Based Non-interactive Arguments},
  booktitle={International Conference on the Theory and Applications of Cryptographic Techniques},
  series={LNCS},
  volume={9665},
  pages={305--326},
  publisher={Springer},
  year={2016}
}

@inproceedings{wang2024trustmis,
  title={{TrustMIS}: Trust-Enhanced Inference Framework for Medical Image Segmentation},
  author={Wang, Fuyi and Ouyang, Jinzhi and Pan, Lei and Zhang, Leo Yu and Liu, Xiaoning and Wang, Yanping and Doss, Robin},
  booktitle={European Conference on Artificial Intelligence},
  series={Frontiers in Artificial Intelligence and Applications},
  year={2024},
  publisher={IOS Press}
}

@inproceedings{wang2024cryptgraph,
  title={{CryptGraph}: An Efficient Privacy-Enhancing Solution for Accurate Shortest Path Retrieval in Cloud Environments},
  author={Wang, Fuyi and Chen, Zekai and Pan, Lei and Zhang, Leo Yu and Zhou, Jianying},
  booktitle={Proceedings of the ACM Asia Conference on Computer and Communications Security},
  year={2024},
  publisher={ACM}
}

@inproceedings{ristenpart2007pop,
  title={The Power of Proofs-of-Possession: Securing Multiparty Signatures against Rogue-Key Attacks},
  author={Ristenpart, Thomas and Yilek, Scott},
  booktitle={International Conference on the Theory and Applications of Cryptographic Techniques},
  year={2007},
  publisher={Springer}
}

@article{gennaro2007secure,
  title={Secure distributed key generation for discrete-log based cryptosystems},
  author={Gennaro, Rosario and Jarecki, Stanis{\l}aw and Krawczyk, Hugo and Rabin, Tal},
  journal={Journal of Cryptology},
  volume={20},
  number={1},
  pages={51--83},
  year={2007},
  publisher={Springer}
}

@inproceedings{herzberg1995proactive,
  title={Proactive secret sharing or: How to cope with perpetual leakage},
  author={Herzberg, Amir and Jarecki, Stanislaw and others},
  booktitle={Annual International Cryptology Conference},
  pages={339--352},
  year={1995},
  organization={Springer}
}

@article{wang2025privacy,
  title={Privacy-Preserving Automated Deep Learning for Secure Inference Service},
  author={Wang, Fuyi and Ouyang, Jinzhi and Zhang, Leo Yu and Pan, Lei and Hu, Shengshan and Liu, Xiaoning and Doss, Robin},
  journal={IEEE Transactions on Dependable and Secure Computing},
  year={2025},
  publisher={IEEE}
}

@inproceedings{chen2023fedward,
  title={{FedWard}: Flexible Federated Backdoor Defense Framework with {Non-IID} Data},
  author={Chen, Zekai and Wang, Fuyi and Zheng, Zhiwei and Liu, Ximeng and Lin, Yujie},
  booktitle={IEEE International Conference on Multimedia and Expo},
  pages={348--353},
  year={2023},
  publisher={IEEE}
}

@inproceedings{long2024fedcl,
  title={{FedCL}: Detecting Backdoor Attacks in Federated Learning with Confidence Levels},
  author={Long, Jinhe and Chen, Zekai and Wang, Fuyi and Cai, Jianping and Liu, Ximeng},
  booktitle={IEEE International Conference on Multimedia and Expo},
  pages={1--6},
  year={2024},
  publisher={IEEE}
}

@inproceedings{Micali2021,
  author={Silvio Micali and Leonid Reyzin and Georgios Vlachos and Riad S. Wahby and Nickolai Zeldovich},
  title={Compact certificates of collective knowledge},
  booktitle={IEEE Symposium on Security and Privacy},
  year={2021},
  pages={626--641},
  publisher={IEEE}
}

@inproceedings{IPA2023,
  author={Sourav Das and Philippe Camacho and others},
  title={Threshold Signatures from Inner Product Argument: Succinct, Weighted, and Multi-threshold},
  booktitle={Proceedings of the ACM SIGSAC Conference on Computer and Communications Security},
  year={2023},
  isbn={9798400700507},
  publisher={Association for Computing Machinery},
  address={New York, NY, USA},
  pages={356--370},
  numpages={15},
  location={Copenhagen, Denmark}
}
